%% file: 0-main.tex
\documentclass[conf]{new-aiaa}
\usepackage[utf8]{inputenc}

\usepackage{graphicx}
\usepackage{amsmath}
\usepackage[version=4]{mhchem}
\usepackage{siunitx}
\usepackage{longtable,tabularx}
\usepackage[normalem]{ulem}
\usepackage{mathtools}
\usepackage{stmaryrd}
\usepackage{amsfonts}
\usepackage{amstext}

\usepackage{subcaption}
\usepackage{float}
\usepackage{multicol}
\usepackage{multirow}
\usepackage[titletoc,toc,title]{appendix}
\usepackage{threeparttable}
\usepackage{url}
\usepackage{booktabs}
\usepackage{algorithm}
\usepackage{algpseudocode}
\newcommand{\heqref}[1]{Eq.~\hyperref[#1]{\eqref{#1}}} 
\newcommand{\heqsref}[2]{Eqs.~\hyperref[#1]{\eqref{#1}} and~\hyperref[#2]{\eqref{#2}}} 
\newcommand{\hmultieqsref}[3]{Eqs.~\hyperref[#1]{\eqref{#1}},~\hyperref[#2]{\eqref{#2}} and~\hyperref[#3]{\eqref{#3}}} 
\newcommand{\hfigref}[1]{\hyperref[#1]{Fig.~\ref{#1}}}
\newcommand{\hfigsref}[2]{\hyperref[#1]{Figs.~\ref{#1}} and~\hyperref[#2]{\ref{#2}}}
\newcommand{\happref}[2]{\hyperref[#1]{Appendix~#2}}
\newcommand{\htablref}[1]{\hyperref[#1]{Table~\ref{#1}}}
\newcommand{\htablsref}[2]{\hyperref[#1]{Tables~\ref{#1}} and~\hyperref[#2]{\ref{#2}}}
\newcommand{\hccite}[1]{\hyperref[#1]{\cite{#1}}}
\newcommand{\secref}[1]{Section~\ref{#1}}

\newcommand{\bff}[1]{\textbf{#1}}

\title{Benchmarking of Quantum Linear System Algorithms for Computational Fluid Dynamics in Aerospace Engineering}

\author{Mohammad Alhawwary \footnote{Advanced Lead Engineer, Computational Modeling and Simulation Team, GE Aerospace Research Center, 1 Research Cir, Niskayuna NY}, Andrew Gallo\footnote{Sr. Staff Software Architect, Digital Technology, GE Aerospace Research Center, 1 Research Cir, Niskayuna NY}, and Ishan Gore\footnote{Sr. Data Scientist, Digital Technology, GE Aerospace Research Center, 1 Research Cir, Niskayuna NY}}
\affil{GE Aerospace, Niskayuna, NY, 12309, USA}
\author{Chao Lu\footnote{Post-doctoral research associate, National Center for Computational Sciences, 1 Bethel Valley Road, Oak Ridge TN}}
\author{Kalyana Chakaravarthi Gottiparthi\footnote{Computational Scientist, National Center for Computational Sciences, 1 Bethel Valley Road, Oak Ridge TN, and AIAA Senior Member}}
\author{Muralikrishnan Gopalakrishnan Meena\footnote{Computational Scientist, National Center for Computational Sciences, 1 Bethel Valley Road, Oak Ridge TN}}
\affil{National Center for Computational Sciences, Oak Ridge National Laboratory, Oak Ridge, TN, 37830, USA}

\begin{document}

\maketitle

\begin{abstract}
Quantum computing for computational fluid dynamics (CFD) has become an active research topic due to its potential to accelerate CFD simulations, especially of high-Reynolds-number ($Re$) turbulent flows that remain intractable classically. In particular, quantum linear system algorithms (QLSAs) have been projected to offer an exponential speed-up in comparison to linear or polynomial scaling for classical solvers. In this work, we benchmark QLSAs within a hybrid quantum-classical CFD workflow in which the linear system arising from the implicit discretization of the Euler equations is solved at every iteration of a nonlinear (Newton) loop, with the goal of establishing a credible and reproducible benchmark of industrial utility. Two algorithms are considered: the canonical Harrow--Hassidim--Lloyd (HHL) algorithm and LuGo, an optimized quantum phase estimation (QPE) implementation that reduces the cost of constructing the QPE block of HHL. The benchmark is the supersonic flow in a 1D divergent nozzle, solved on ideal statevector and finite-shot simulators. HHL reproduces the classical solution, but about 100k shots are needed to reach 2$\%$ relative error, and the matrix condition number, which grows with the CFL number, governs circuit cost, accuracy, and trial-to-trial variability. LuGo delivers 28-56$\times$ end-to-end speed-ups over baseline HHL with no loss of accuracy or fidelity, and a structured rewrite of its QPE circuit reduces the depth by about another order of magnitude, yet the resulting circuits remain too deep for current quantum hardware. We also discuss how the evolving quantum software stack affects benchmark reproducibility and identify key improvements required before QLSAs can accelerate industrial CFD in the noisy intermediate-scale quantum (NISQ) era.

\footnote[9]{\textbf{Notice:} This manuscript has been authored in-part by UT-Battelle, LLC, under contract DE-AC05-00OR22725 with the US Department of Energy (DOE). The US government retains and the publisher, by accepting the article for publication, acknowledges that the US government retains a nonexclusive, paid-up, irrevocable, worldwide license to publish or reproduce the published form of this manuscript, or allow others to do so, for US government purposes. DOE will provide public access to these results of federally sponsored research in accordance with the DOE Public Access Plan (\href{https://www.energy.gov/doe-public-access-plan}{https://www.energy.gov/doe-public-access-plan}).}
\end{abstract}

\section{Nomenclature}

{\renewcommand\arraystretch{1.0}
\noindent\begin{longtable*}{@{}l @{\quad=\quad} l@{}}
$CFL$  & Courant-Friedrichs-Lewy number \\
$\Delta t$ & discrete time-step \\
$\kappa$ & matrix condition number \\
$N_{\text{shots}}$ & number of measurement shots \\
$QPE$ & quantum phase estimation \\
$NISQ$ & noisy intermediate-scale quantum \\
$F$ & solution or circuit fidelity 
\end{longtable*}}

\section{Introduction}
\label{sec:intro}
\input{2-intro}

\section{Methodology}

\subsection{The Euler system of equations in 1D} \label{sec:euler_1d_eqns}
In this section, we present the Euler system of equations in 1D as follows:
\begin{equation}
\label{eqn:1deuler}
    \frac{\partial Q}{\partial t} + \frac{\partial F}{\partial x} - G = 0,
\end{equation}
where
\begin{alignat}{2}
    \begin{split}
    \label{eqn:1deuler_qfg_def}
       Q &= \left[\rho, \rho u, \rho e_t \right]^T,\\
       F &= \left[\rho u,\rho u^2 +p, \rho u H \right]^T,\\
       G &= - \frac{1}{S} \frac{dS}{dx} \left[\rho u, \rho u^2, \rho u H \right]^T.
    \end{split}
\end{alignat}

In~\heqref{eqn:1deuler}, $Q$ represents the vector of conservative variables (unknown), $F$ is the vector of fluxes, $G$ is the source term representing the area change described by $S(x)$.

The flow variables are defined as; $\rho$ as flow density, $u$ is the velocity, $H = e_t + \frac{p}{\rho}$ is the total enthalpy, while $e_t = \frac{p}{(\gamma-1)} + \frac{1}{2}\, \rho u^2$ is the total energy and $p$ is the static pressure.

The domain is discretized into a set of several elements $N_{elem}$ in 1D with uniform size $\Delta x$ and a finite-volume (FVM) formulation centered on cells is utilized for spatial discretizations. Integrating the 1D Euler system into the control volume $i$ yields the semi-discrete update,
\begin{equation}
\frac{dQ_i}{dt} = -\frac{1}{\Delta x_i}\left(F_{i+\frac{1}{2}}-F_{i-\frac{1}{2}}\right)+G_i,
\label{eqn:semidiscrete}
\end{equation}
where second-order MUSCL reconstruction provides left and right interface states, and the Rusanov approximate Riemann solver~\cite{Rusanov1962Calculation} computes the interface flux,
\begin{equation}
F_{i+\frac{1}{2}} = \frac{1}{2}\left(F_L+F_R\right) - \frac{1}{2}\,\alpha_{i+\frac{1}{2}}\left(Q_R-Q_L\right),
\label{eqn:rusanov}
\end{equation}
with $\alpha_{i+\frac{1}{2}} \approx |\bar{u}| + \bar{c}$ estimated from the averaged wave speeds at the interface.

For implicit time integration with backward-differentiation (BDF) schemes, the spatial residual $R_i(Q) = -(F_{i+\frac{1}{2}}-F_{i-\frac{1}{2}})/\Delta x_i + G_i$ is linearized to the current iteration, producing a linear system for increments in the solution $\Delta Q$,
\begin{equation}
\left[\frac{a_q}{\Delta t}\,I + \frac{\partial R}{\partial Q}\right]\Delta Q = -R(Q^n) + \mathcal{T}_{\mathrm{src}},
\label{eqn:linearsystem}
\end{equation}
where $a_q$ is the coefficient of the \bff{BDF} scheme and $\mathcal{T}_{\mathrm{src}}$ collects the contributions of time-history. The Jacobian $\partial R/\partial Q$ is approximated by finite differences.~\heqref{eqn:linearsystem} is an inexact Newton system that requires the solution of the linear system equation $A\,x=b$, where $x=\Delta Q$ is the update for the solution vector. This equation is to be solved using the different \bff{QLSAs} under consideration in this paper. For comparison with classical computing, we solve this equation~\heqref{eqn:linearsystem} using \bff{LU} decomposition and \bff{GMRES} algorithms as our reference alternatives.

\subsection{Hybrid classical-quantum framework} \label{sec:hybrid_solver}
\begin{figure}[h]
\centering
    \includegraphics[width=0.8\textwidth]{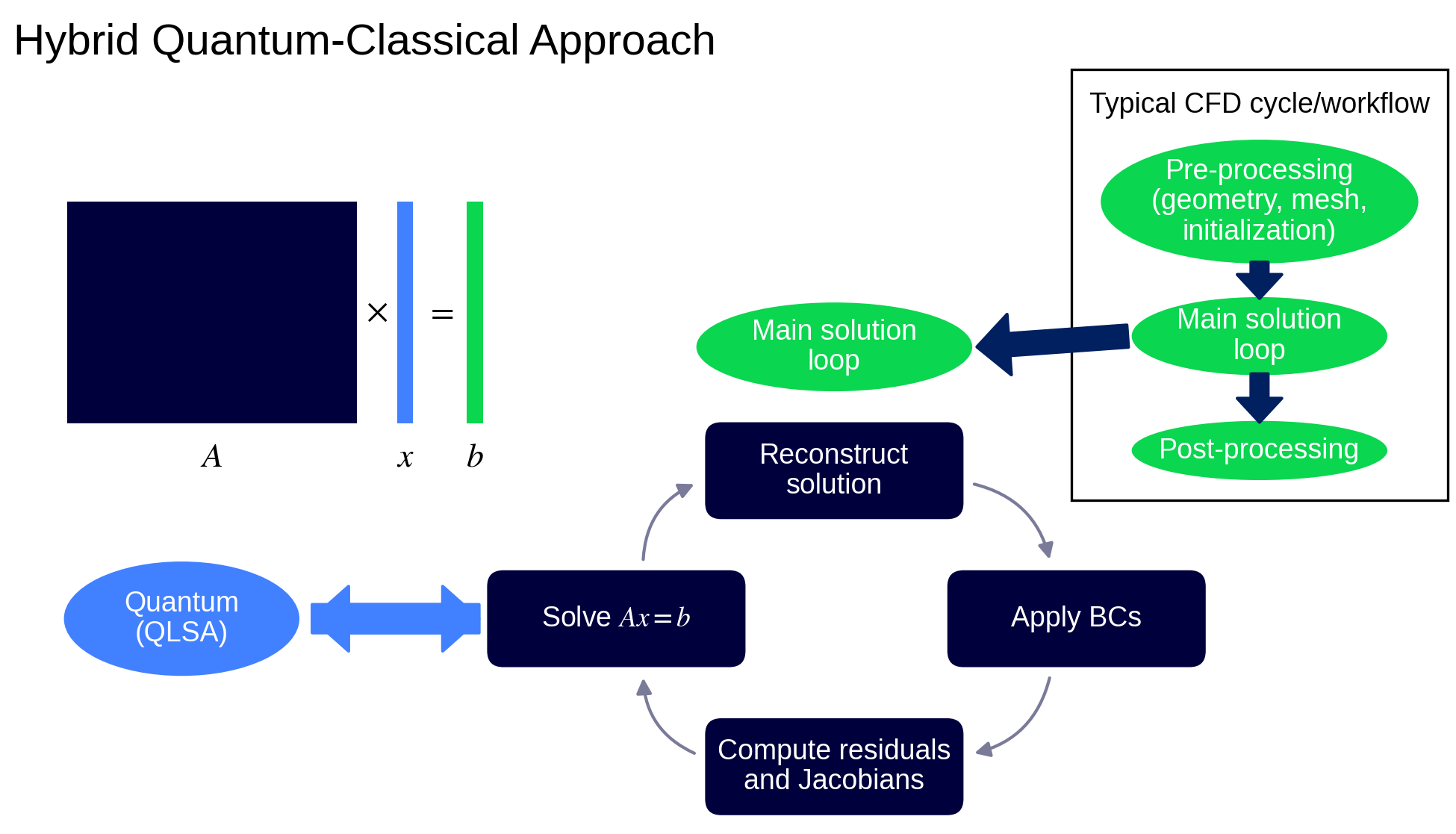} 
\caption{Workflow of the hybrid quantum-classical \bff{CFD} cycle}
    \label{fig:hybrid_classical_quantum}
\end{figure}

In this paper, we employ \bff{QLSA} algorithms in an iterative solution loop typical of a steady \bff{CFD} solution process or the inner iterations of an unsteady \bff{CFD} problem. Some of the early applications of such algorithms in the literature~\cite{hele-shaw-meena} just focused on cases where the system is only solved once, whereas our \bff{CFD} solver works in a coupled hybrid classical-quantum iterative workflow. At each iteration, the Jacobian and residuals are computed, the LHS matrix is assembled classically, the linear system is solved either by a classical solver such as the \bff{LU, GMRES} or by quantum \textbf{QLSA} solvers such as the \textbf{HHL}. Finally, the new solution is updated and the loop starts again until convergence based on the L$_2$ norm of residuals. This iterative approach shown in~\hfigref{fig:hybrid_classical_quantum} allows us to track not only the quality of the linear solution but also the cumulative impact of shot noise, reconstruction variability, and matrix conditioning on the convergence of the overall \textbf{CFD} process. The pseudo code for this process is shown below,
\begin{small}
\begin{verbatim}
Given Q^0, tolerances, and max outer/inner iterations
for n = 1..N_outer:
    assemble residual R(Q^n)
    for k = 1..N_inner:
        build Jacobian and linear system A dQ = b
        preprocess A,b (pad -> Hermitian -> scale)
        solve dQ (HHL or LU/GMRES baseline)
        reconstruct and update Q <- Q + dQ
        if inner residual target met: break
    if global residual target met: break
return converged flow field and run diagnostics
\end{verbatim}
\end{small}
This pseudocode is intentionally written with a solver-agnostic linear-system step so that algorithm comparisons remain fair: the surrounding CFD loop is fixed, and only the linear solver path is exchanged.

The implementation of the solver including the classical algorithms is all done in \textit{python} \textit{v3.11}. The \bff{QLSA} especially the \bff{HHL} and \bff{LuGo} are also implemented in \textit{python}~\cite{q8020-qls, anedumla-qls} and utilize the \bff{Qiskit} library from \bff{IBM}~\cite{qiskit2024}. 

The numerical experiments reported in this paper are organized through an
in-house experiment-management framework that
sits above the solver and the quantum backend. Its role is twofold: to drive
parameter sweeps reproducibly across heterogeneous compute resources, and to
capture a complete, structured record of every run so that comparisons across
algorithms (\textbf{HHL}, \textbf{LuGo-enabled} \textbf{HHL}, classical
\textbf{LU}/\textbf{GMRES}), backends (statevector, shot-based, and hardware device models), and case parameters (CFD parameters, shot count,
trial index) are reproducible. 

The developed benchmarking framework executes parameter sweeps consistently across local systems and HPC resources while automatically capturing the metadata needed for reproducible comparison. For each run, the framework records a structured description of the experiment, software environment, backend configuration, circuit and execution statistics, and solution-quality metrics, whether obtained directly from instrumented solvers or reconstructed from solver outputs. This design is especially important in quantum computing, where software stacks, hardware calibrations, and backend interfaces evolve rapidly and can otherwise make reported results difficult to reproduce or interpret. By storing run context as a first-class output and reconciling solver-specific reporting into a common comparison schema, the framework enables disciplined, multi-case benchmarking of quantum and classical methods for CFD-relevant linear systems. The metadata categories captured for each run are listed in~\secref{sec:software-stacks}.

\subsection{Quantum Algorithms for CFD} \label{sec:quantum_comput_algorithms}
The quantum methods considered in this work are aimed at the linear algebra kernel that appears inside the implicit \bff{CFD} update. Classical \bff{LU} and \bff{GMRES} remain the practical baseline methods for this study because they produce updates to the direct classical solution and provide a stable reference for accuracy and convergence. The quantum algorithms are therefore treated as benchmark candidates whose value must be assessed relative to those classical baselines rather than in isolation.

\subsection{The HHL algorithm} \label{sec:hhl_algorithm}

The Harrow-Hassidim-Lloyd (\textbf{HHL}) algorithm~\cite{hhl} solves
$A x = b$ for a Hermitian $A$ by encoding $b$ as a quantum state, extracting spectral information from
$A$ via Quantum Phase Estimation (\textbf{QPE}), applying an
eigenvalue-dependent reciprocal rotation, and uncomputing the spectral register
to leave a state proportional to the solution $x$. The algorithm has a well-known
asymptotic complexity
\begin{equation}
\mathcal{O}\!\left( \log(N)\, s^{2}\, \kappa^{2} / \epsilon \right),
\label{eq:hhl-scaling}
\end{equation}

where $N$ is the system size, $s$ is the sparsity of $A$, $\kappa = \kappa(A)$
is the condition number, and $\epsilon$ is the target solution accuracy. This
exponential advantage in $N$ over classical solvers is the basis of the
algorithm's appeal for \textbf{CFD}.

Its use in \bff{CFD} is limited by several numerical requirements. The matrix presented to the algorithm should be sparse, well-conditioned, and compatible with Hermitian treatment. Additionally, the system size should be a power of two to be represented (encoded) into qubits. Since \bff{CFD} Jacobians are generally neither naturally Hermitian nor sized as powers of two, preprocessing is required before circuit generation. In practice, this means padding the matrix and vector to compatible dimensions, transforming the linear system into a Hermitian representation, and scaling the system to improve spectral behavior. These steps do not invalidate the benchmark, but they are part of the true algorithmic cost and therefore must be included in any fair assessment. Another practical issue is that \bff{HHL} does not directly return a classical solution vector. Instead, it produces a quantum state from which a usable update must be reconstructed through measurement and post-processing. For iterative \bff{CFD} workflows, this reconstruction step is important because it introduces shot dependence, statistical variability, and additional cost at each solution. For that reason, the role of \bff{HHL} in this paper is not to claim immediate superiority over classical solvers, but to provide a disciplined reference point for studying how \bff{QLSA} behave when embedded in a \bff{CFD} workflow.

For a Hermitian system matrix $A$ with spectral decomposition
$A = \sum_j \lambda_j \, |u_j\rangle\langle u_j|$, the right-hand side is
expanded in the eigenbasis as $|b\rangle = \sum_j \beta_j |u_j\rangle$.
\textbf{HHL} then proceeds in five conceptual steps:

\begin{enumerate}
  \item \emph{State preparation.} Load the normalized vector
        $|b\rangle = b / \|b\|$ into an $n_b$-qubit register, where
        $n_b = \lceil \log_2 N \rceil$.
  \item \emph{Quantum Phase Estimation.} Use an $n_t$-qubit clock register and
        controlled applications of $U^{2^k} = e^{i A 2^k t_0}$ to entangle
        eigenphases with the clock:
        \begin{equation}\label{eqn:hhl_qpe}
          \sum_j \beta_j |u_j\rangle |0\rangle^{\otimes n_t}
          \;\xrightarrow{\,\text{QPE}\,}\;
          \sum_j \beta_j |u_j\rangle |\tilde{\lambda}_j\rangle ,
        \end{equation}
        where $\tilde{\lambda}_j$ is an $n_t$-bit approximation of $\lambda_j$.
  \item \emph{Eigenvalue inversion.} Apply a controlled rotation from a single
        ancilla register $|a\rangle$ to all clock registers:
        \begin{equation}
          |\tilde{\lambda}_j\rangle |0\rangle_a
          \;\to\;
          |\tilde{\lambda}_j\rangle
          \!\left(
              \sqrt{1 - \tfrac{C^2}{\tilde{\lambda}_j^{\,2}}}\,|0\rangle_a
              + \tfrac{C}{\tilde{\lambda}_j}\,|1\rangle_a
          \right),
          \qquad C \le \min_j |\tilde{\lambda}_j| .
        \end{equation}
  \item \emph{Uncomputation.} Run inverse \textbf{QPE} on the clock register to
        disentangle the eigenphase information, leaving the solution amplitudes
        $\beta_j / \tilde{\lambda}_j$ on the state register.
  \item \emph{Post-selection and reconstruction.} Measure the ancilla; conditional
        on outcome $|1\rangle_a$ the state register holds (a normalized form of)
        $|x\rangle = A^{-1}|b\rangle / \|A^{-1}|b\rangle\|$. The classical vector
        $x$ is then recovered by sampling (shots) and rescaling by $\|b\|$.
\end{enumerate}

\begin{figure}[H]
\centering
\includegraphics[width=0.75\columnwidth]{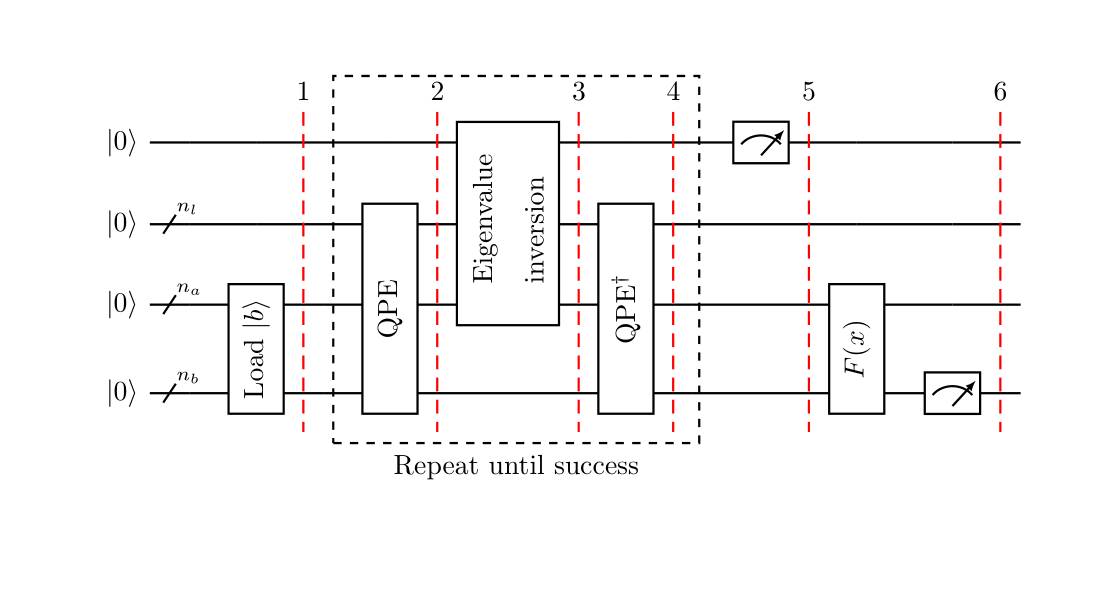}
\caption{The \bff{HHL} algorithm. Vector $b$ is encoded as a quantum state $|b\rangle$ and probed by Quantum Phase Estimation (\bff{QPE}). Measurements across all qubits yield the solution state $|x\rangle$ after post-processing~\cite{hhl-diagram}.}
\label{fig:hhl-diagram}
\end{figure} 

Each circuit execution produces a bitstring representing the state of all measured qubits. The solution is reconstructed by accumulating the probability distribution over the solution register. This approach reconstructs the probability amplitudes from the measurement statistics, requiring $O(N)$ to $O(N^2)$ shots for an accurate reconstruction of a $N$-dimensional solution vector. The final scaling of $\|b\|$ restores the solution to the correct magnitude, since \bff{HHL} operates on the normalized input $|b\rangle = b/\|b\|$. 
%
\subsection{The QPE-optimized LuGo algorithm} \label{sec:lugo_algorithm}
\begin{figure}[h!]
\centering
\includegraphics[width=0.65\columnwidth]{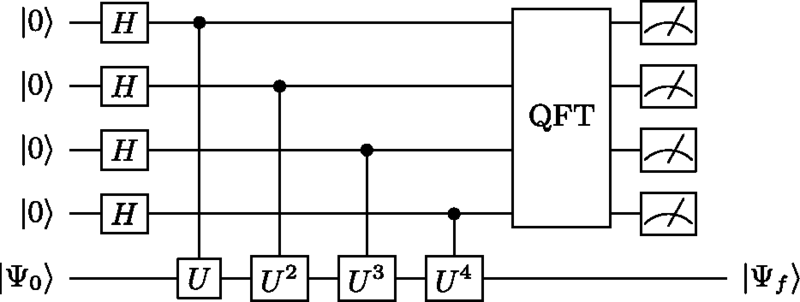}
\caption{Quantum Phase Estimation (QPE) circuit}
\label{fig:qpe}
\end{figure}

%
The dominant cost of \textbf{HHL} for our \textbf{CFD} workloads is not
post-processing or measurement, but circuit construction itself, that is building
the \textbf{QPE} block requires controlled applications of $U^{2^{j}}$ for
$j = 0, 1, \dots, k-1$, where $U = e^{iAt_0}$ and $k$ is the width of the clock-register, as shown in~\hfigref{fig:qpe}. The standard \textbf{QPE} construction generates these by repeatedly
replicating the first controlled-$U$ circuit, so the gate count and circuit
depth grow as $\mathcal{O}(2^{k} C(U))$, where $C(U)$ is the cost of the
single controlled-unitary block. This exponential blowup in $k$ is what
prevents \bff{CFD} applications from scaling to larger problem sizes under the standard implementation.

The \textbf{LuGo} approach~\cite{ornl-lugo} addresses this exponential blowup by
generating each controlled $U^{2^{j}}$ independently from a classically pre-computed matrix exponential rather than by replicating
the $j=0$ circuit $2^{j}$ times. Because each branch is independent, the $k$
controlled-unitaries can be synthesized in parallel.

Given a Hermitian operator $A$, \textbf{LuGo}
constructs the \textbf{QPE} circuit as follows:

\begin{enumerate}
  \item Classical matrix exponentials in parallel. For each
        $j = 0, 1, \dots, k-1$, compute
        \begin{equation}
          U_{j} \;=\; e^{i A\, 2^{j} t_{0}}
          \label{eq:lugo-uj}
        \end{equation}
        on the host using a scaling-and-squaring algorithm~\cite{almohyhigham2010},
        which has complexity $\mathcal{O}(\log j)$ in the exponent. The $k$
        evaluations are independent and distributed across CPU threads.
  \item Independent controlled-unitary synthesis. Each $U_{j}$ is
        decomposed into a controlled gate $Q_{j}$ via the default unitary gate decomposition method built into Qiskit, again in parallel.

  \item Assembly. Apply Hadamards to a $k$-qubit clock register,
        prepare the input state $|\phi\rangle = |b\rangle$, append
        $Q_{0}$, $Q_{1}$, $\ldots$, $Q_{k-1}$ acting on clock qubit~$j$ and
        the state register, and finish with an inverse \textbf{QFT}, yielding

\begin{equation}
\begin{aligned}
&\tfrac{1}{\sqrt{2^{k}}} \sum_{j=0}^{2^{k}-1} |j\rangle |\phi\rangle \\
&\quad \xrightarrow{\;\text{c-}U\;}\;
\tfrac{1}{\sqrt{2^{k}}} \sum_{j=0}^{2^{k}-1} e^{2\pi i j \lambda} |j\rangle |\phi\rangle \\
&\quad \xrightarrow{\;\text{iQFT}\;}\;
|\tilde{\lambda}\rangle |\phi\rangle .
\end{aligned}
\end{equation}

\end{enumerate}

The output is a modified \textbf{QPE} circuit to replace the original one in the
\textbf{HHL} block of~\hfigref{fig:hhl-diagram}. In this regard, \textbf{LuGo} changes how the circuit is generated, not what it computes. For a circuit with $k$ clock qubits and a single controlled-unitary cost
$C(U)$, the gate complexity to generate the \textbf{QPE} block reduces from
$\mathcal{O}(2^{k} C(U))$ for standard construction to
$\mathcal{O}(k\, C(U))$ for \textbf{LuGo} while the qubit count
is unchanged. The practical cost reduction due to this implementation of the \bff{QPE} algorithm using the \bff{LuGo} approach will be discussed in detail in~\secref{sec:lugo-results} for the 1D Nozzle benchmark.

%
%
\section{Results and Discussion} \label{sec:results}
\subsection{The 1D Nozzle problem} \label{sec:nozzle_problem}
\begin{figure}[ht!]
\centering
\includegraphics[width=0.6\columnwidth]{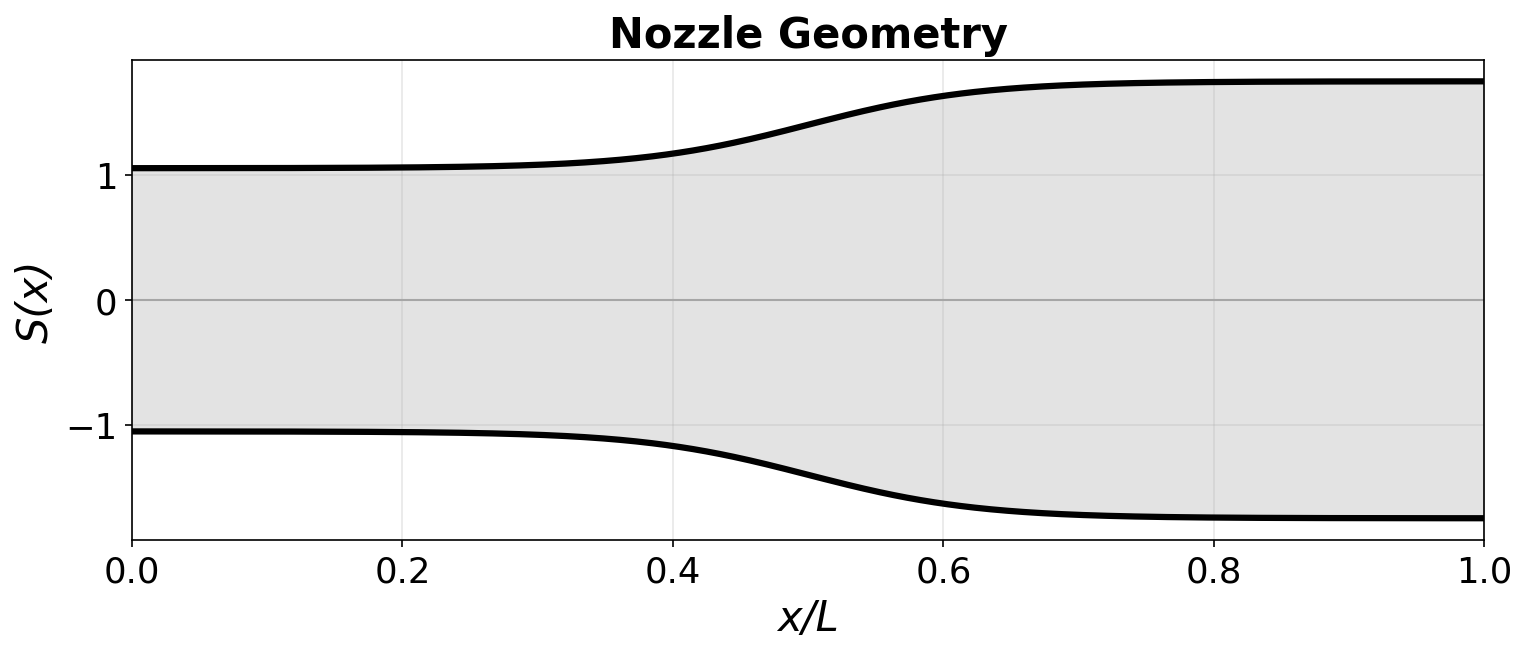}
\caption{Geometry of the supersonic divergent nozzle.}
\label{fig:nozzle}
\end{figure}

In this section, we present the benchmark case used in this study, that is, a supersonic flow in a 1D divergent nozzle,~\hfigref{fig:nozzle}. For this problem, the Euler system of equations in 1D is presented in~\secref{sec:euler_1d_eqns}. The source term $G$ in~\heqref{eqn:1deuler_qfg_def} is responsible for the area change described by $S(x)$,
\begin{equation}
    \label{eqn:nozzle_area_eqn}
    S(x) = 1.398 + 0.347 \tanh{\left(0.8x - 4\right)}, \quad x \in [0, L].
\end{equation}

The case   is for a steady supersonic flow inside a divergent nozzle with a supersonic inlet. The initial condition is a uniform flow that follows the inlet configuration. The inlet boundary condition (BC) consists of an inlet Mach number $M_{in}=1.5$, while the inlet $p_{in}=2000$ psi, the inlet temperature $T_{in} = 512 \, R^o$, the gas constant $R_{gas}=1716\, \left(ft\cdot lbf\right)/\left(slug \cdot R^{o}\right)$, and the specific heat ratio $\gamma=1.4$. The exit boundary condition is a full supersonic exit BC where all variables are extrapolated from inside the domain. This case serves as the benchmark for the comparative study of the \bff{QLSA} solvers considered against the classical linear solvers. 

\subsection{Results for the HHL algorithm} \label{sec:hhl_results}
\subsubsection{Simulation on idealized simulators} \label{sec:ideal_sim_results}
\begin{figure}[ht!]
\begin{center}
\begin{subfigure}[h]{0.48\textwidth}
\includegraphics[width=0.99\columnwidth]{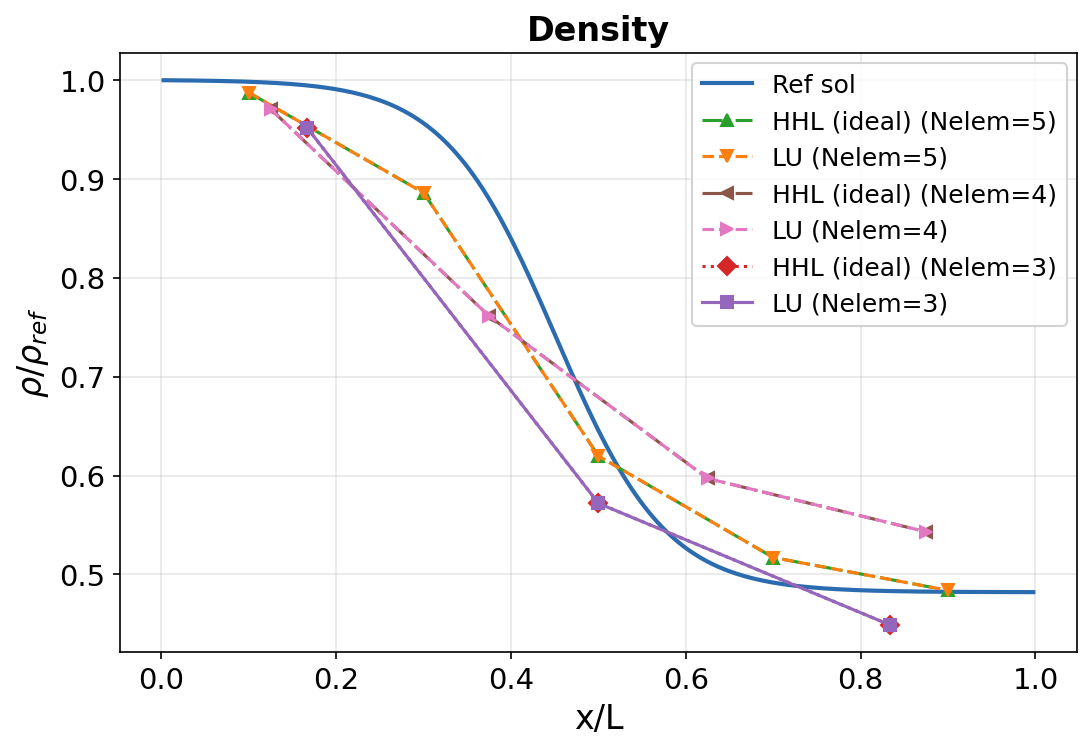}
\caption{Density}
\end{subfigure}\,
\begin{subfigure}[h]{0.48\textwidth}
\includegraphics[width=0.99\columnwidth]{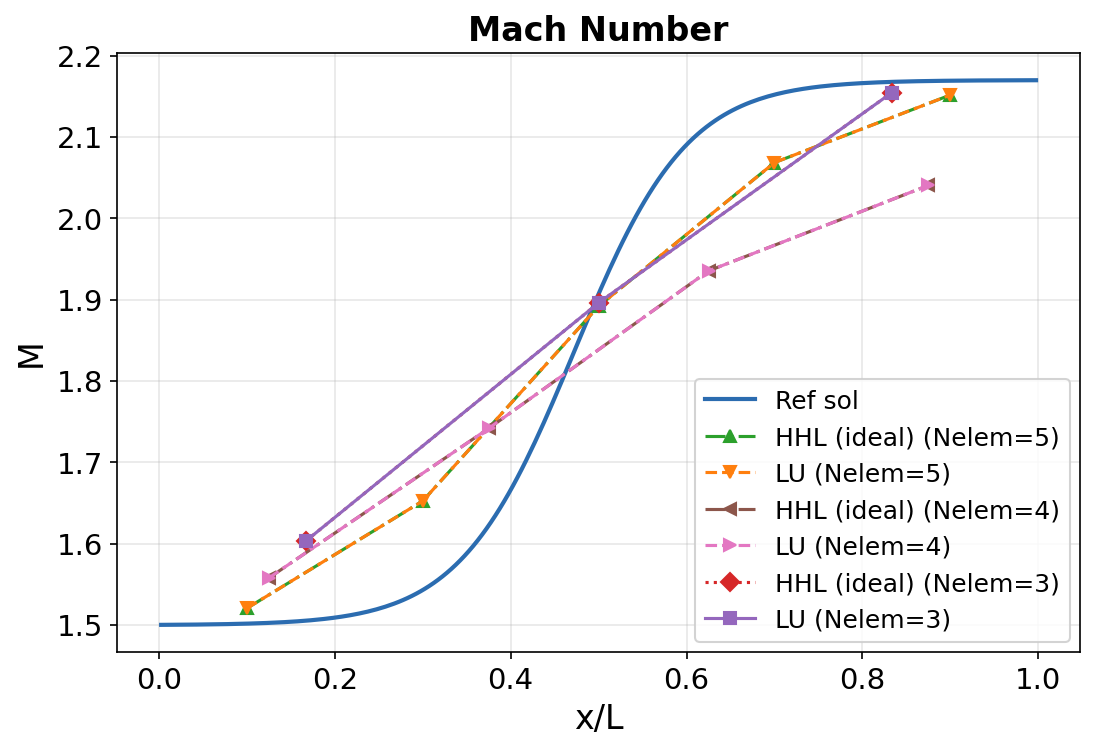}
    \caption{Mach number}
\end{subfigure}
\end{center}
\caption{Comparison of the nozzle flow results using quantum HHL and classical LU for different mesh sizes. For the HHL solver we use an exact noise-free statevector simulation approach.}
\label{fig:nozzle-primitive-profiles}
\end{figure}

In this section, we test the model problem defined in~\secref{sec:nozzle_problem} on idealized quantum simulators (on classical machines) without any quantum noise modeling or statistical modeling. The purpose of this test is to verify the correctness, accuracy, and fidelity of the quantum \bff{QLSA} algorithm if we have a noise-free or fault-tolerant quantum computer. This also serves as a reference for the shot-based study, where statistical noise is introduced, and for the circuit studies targeting \bff{IBM} device models (fake backends) in~\secref{sec:custom-transpilation}.

The matrix of the system $\left[A\right]_{N\times N}$ has a size $N= N_{elem} \times nDOF = 3\times N_{elem}$ that is related to the number of elements $N_{elem}$ and the number of unknown degrees-of-freedom $nDOF=3$ which are $\vec{Q} = \left(\rho, \rho u, \rho e_t\right)$ for this problem of the model. As mentioned in~\secref{sec:hhl_algorithm}, \bff{HHL} requires the system matrix $A$ to be of Hermitian type which is not the case usually in \bff{CFD} and this means we will need to transform our system matrix into hermitian type which we perform classically in the following steps:
\begin{enumerate}
    \item If $N \neq 2^m$, where $m$ is an integer, we pad $A$ by a $n_{pad}$ number of zeros such that its new size $N_{pad} = 2^m$ is the smallest possible $m$.
    \item Convert $A$ to $A^H_{N_h \times N_h}$, $N_h=2\times N_{pad}=2^{m+1}$,
    \begin{equation} \label{eqn:A_herm}
        A_{N\times N} \rightarrow A^H_{N_h \times N_h} = \left[\begin{matrix}
            0 & A \\
            A^* & 0
        \end{matrix}\right],
    \end{equation}
    where $A^*$ is the conjugate transpose of $A$.
\end{enumerate}

The iterative loop is required to converge the residuals for this case up to a certain predefined tolerance for the $L_2$ norm of the total residuals of all equations which in this case is about 1e-10 drops relevant to the initial residual. For this noise-free idealized case, the quantum solver takes about 8 iterations to converge to the required tolerance compared to only 3 iterations for the classical LU solver.

The results of the simulations for this case using the quantum \bff{HHL} algorithm and the classical \bff{LU} algorithm are presented in ~\hfigref{fig:nozzle-primitive-profiles}. In this figure, we can see that the results of the \bff{HHL} algorithm agree very well with the classical results. We can also see that these results are only for a smaller number of elements $N_{elem} = \{3,4,5\}$, which corresponds to a Hermitian matrix size of $N_h = 2\times\left(3\times N_{elem} + n_{pad}\right)=32$ for all these cases. In this case, the number of qubits required for state register is the same for the three $N_{elem} = \{3,4,5\}$ sizes, which is $n_b = \log_{2} (32) = 5$ qubits. The remaining required qubits for the \bff{HHL} algorithm are allocated as shown in~\htablref{tab:hhl-qubits}. The width of the clock-register $n_t$ is set so that the smallest resolvable eigenvalue is below $1/\kappa$. In practice, $n_t \sim \lceil \log_2(\kappa/\epsilon) \rceil$, which couples the qubit count directly to the condition number of $A$.

\begin{table}[ht!]
  \centering
  \caption{Qubit budget for the 1D nozzle \textbf{HHL} circuit.}
  \label{tab:hhl-qubits}
  \begin{tabular}{|l|c|l|}
    \hline
    Register & Qubits & Role \\
    \hline
    State $|b\rangle / |x\rangle$ & $n_b = 5$  & Input/output amplitudes \\
    Clock (\textbf{QPE})          & $n_t \approx 8$ & Eigenvalue precision \\
    Inversion ancilla             & $n_a = 1$  & Controlled $1/\lambda$ rotation \\
    \hline
    \textbf{Total}                & $\approx 14$ & \\
    \hline
  \end{tabular}
\end{table}
%
\subsubsection{Shot-based study using the \bff{HHL} algorithm} \label{sec:hhl_shots_results}

\begin{figure}[ht!]
\begin{center}
    \begin{subfigure}[h]{0.48\textwidth}      
    \includegraphics[width=0.99\columnwidth]{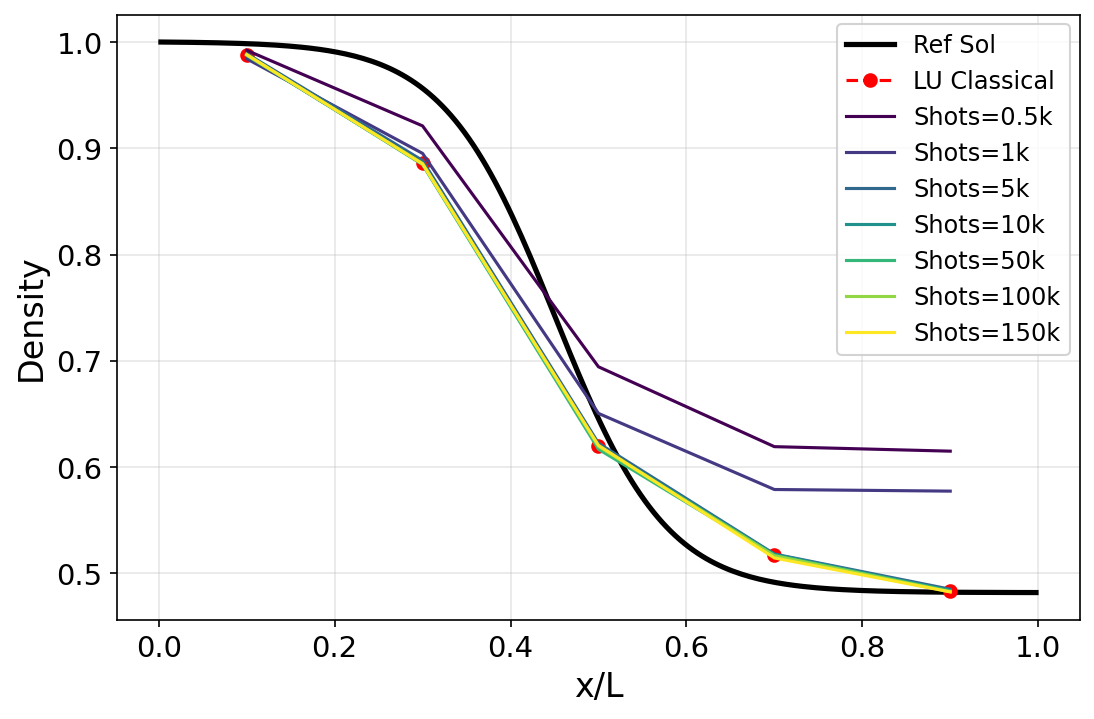}
        \caption{Density}
    \end{subfigure}\,
    \begin{subfigure}[h]{0.48\textwidth}
        \includegraphics[width=0.99\columnwidth]{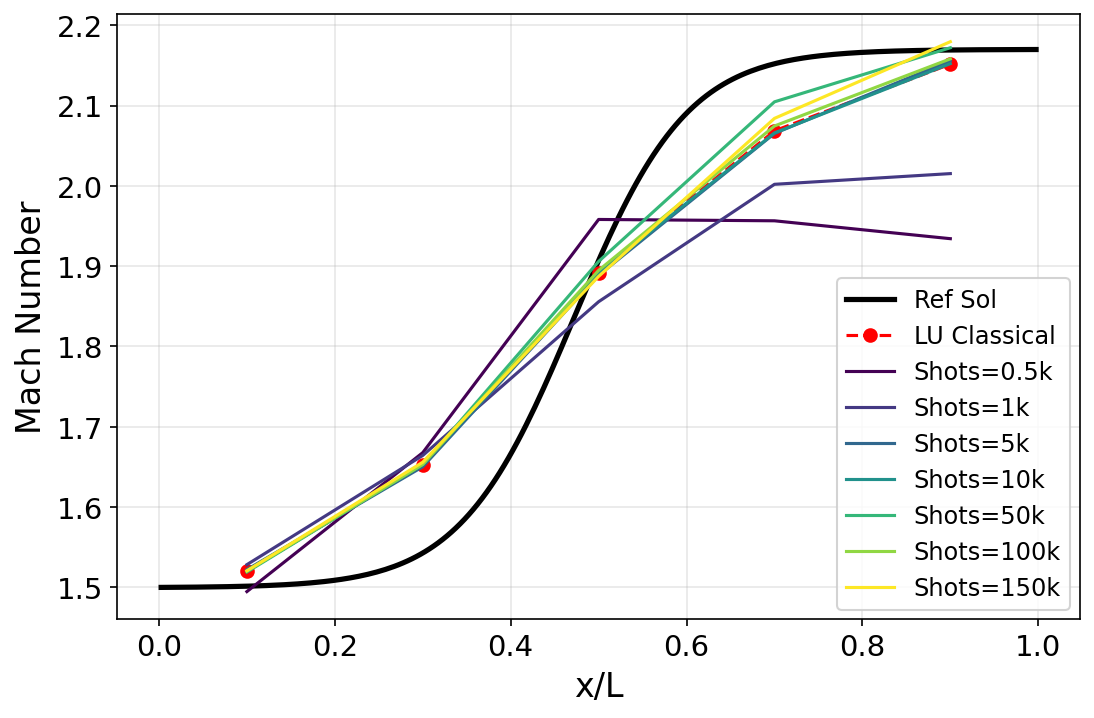}
        \caption{Mach number}
    \end{subfigure}
\end{center}
\caption{Comparison of the final solution results for the 1D nozzle case with $N_{\text{elem}}=5$ using classical LU and quantum HHL algorithms. The quantum-assisted (HHL) simulation results are based on the mean of 10 trial runs with different shot counts.}
\label{fig:nozzle-shot-trials}
\end{figure}

In order to quantify the effect of shot-based measurements and the statistical trial-to-trial variability in fixed solver and case settings, we performed a shot-based study in which 10 repeated nozzle runs/trials were executed with identical numerical controls and backend configuration. The objective was to separate discretization errors from the reconstruction variability introduced by finite-shot quantum measurement. This study is still simulated on classical machines without any quantum noise modeling.

\begin{figure}[ht!]
\centering
\includegraphics[width=0.8\columnwidth]{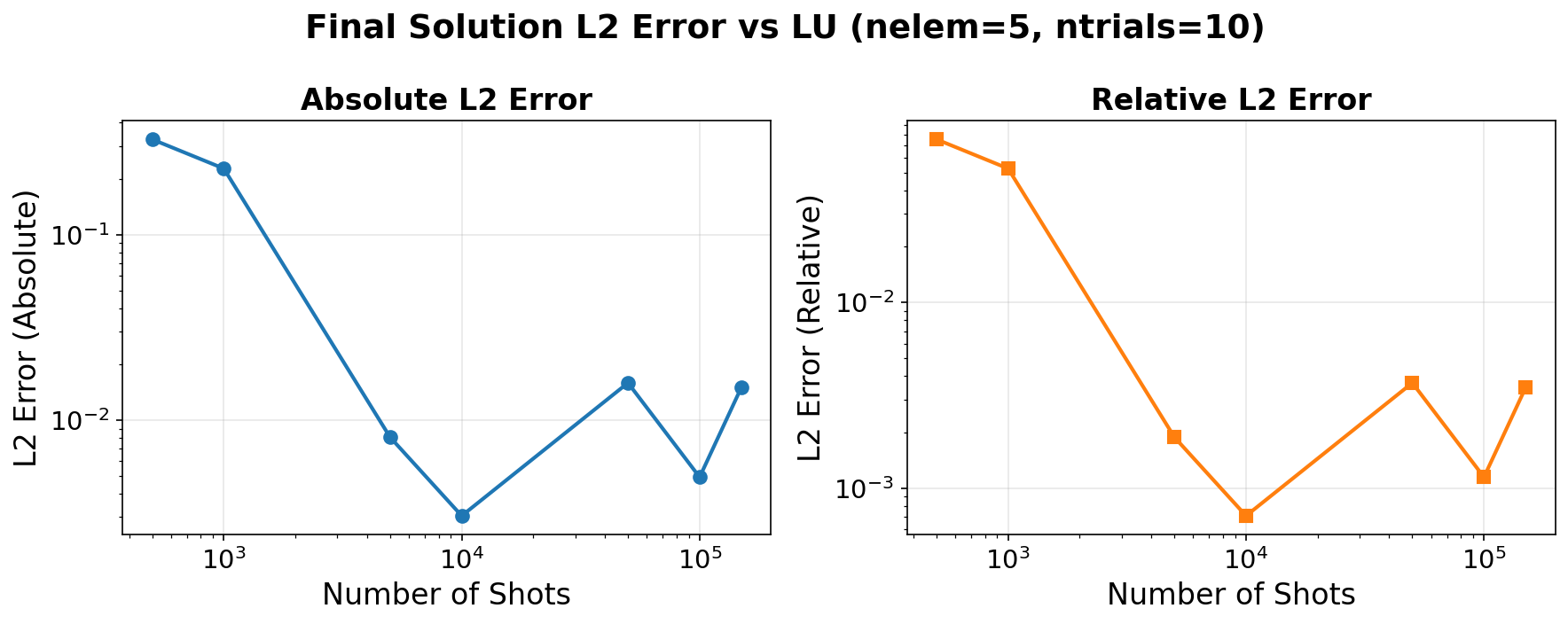}
\caption{$L_2$ error of the final iteration results for the conservative variables in comparison to the classical results of the \bff{LU} method for the 1D nozzle problem.}
\label{fig:nozzle-l2_error_q}
\end{figure}

~\hfigref{fig:nozzle-shot-trials} shows the final results for the flow variables and the comparisons between the shot-based studies and the classical solutions as a reference for the same number of elements and solver settings. From this figure, it is clear that increasing the number of shots and taking the average over the 10 trials improves the accuracy of the raw flow variable results. A minimum of $100k$ shots might be required to achieve reasonable accuracy $2\%$ relative error as can be seen in~\hfigref{fig:nozzle-l2_error_q} where we computed the $L_2$ norm of the error of the final results of the conservative variables. The shot-based simulations were stopped at a maximum iteration number of $15$ due to limitations on the speed of the solver as will be discussed later. 

\begin{figure}[ht!]
\centering
\includegraphics[width=0.75\columnwidth]{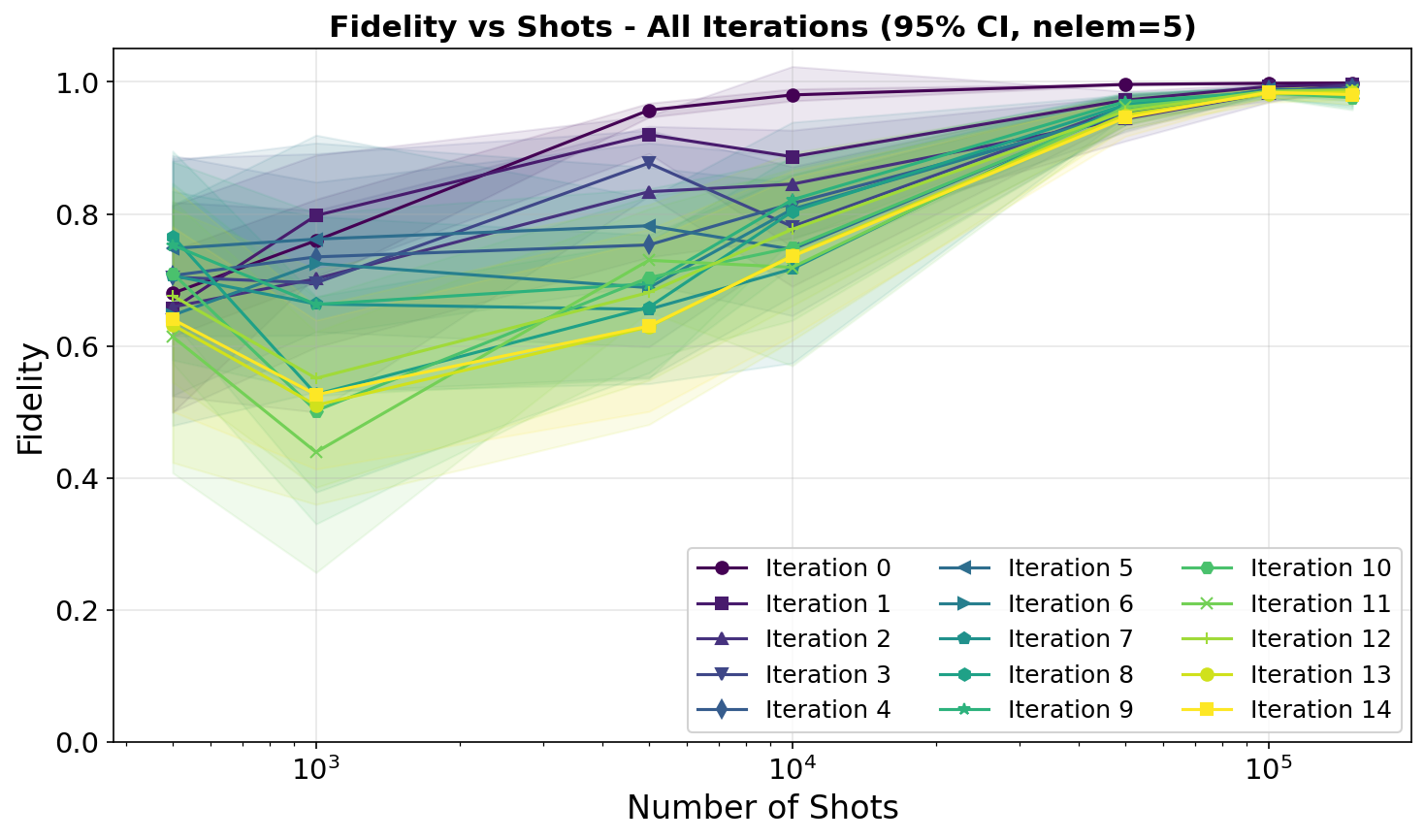}
\caption{Fidelity versus shot count with confidence intervals across iterations, highlighting uncertainty reduction with increased sampling.}
\label{fig:nozzle-fidelity-shots-ci}
\end{figure}

In order to gain more insight with-respect-to the uncertainty and error propagation we can also look at the quantum fidelity of the solution for every iteration and number of shots as shown in~\hfigref{fig:nozzle-fidelity-shots-ci}. We can immediately notice that the variability of the solution across different trials decreases as we increase the number of shots as expected. Furthermore, increasing the number of shots also improves the fidelity, as can be seen from this figure. These observations are consistent across all iterations.

\begin{figure}[ht!]
\centering
\includegraphics[width=0.6\columnwidth]{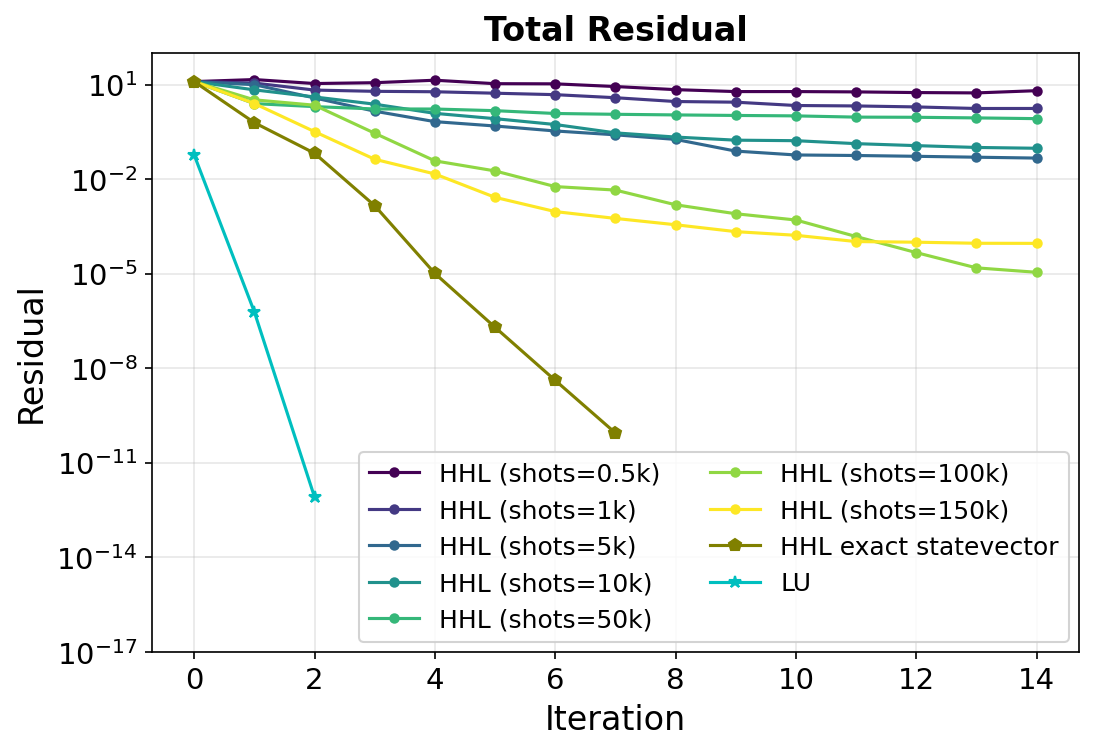}
\caption{Residual-history comparison for the nozzle case, used to evaluate iterative stability and convergence behavior.}
\label{fig:nozzle-residual-history}
\end{figure}

The performance of the \bff{HHL} solver in the iterative loop of the \bff{CFD} solver workflow can be assessed based on monitoring the convergence of the $L_2$ norm of the residuals presented in~\hfigref{fig:nozzle-residual-history}. From this figure we can conclude that in terms of speed the classical algorithm has the upper edge and that one needs an extremely large number of shots that have the same convergence rate as a fault-tolerant or idealized quantum computer model. 

\begin{figure}[ht!]
\centering
\includegraphics[width=0.99\columnwidth]{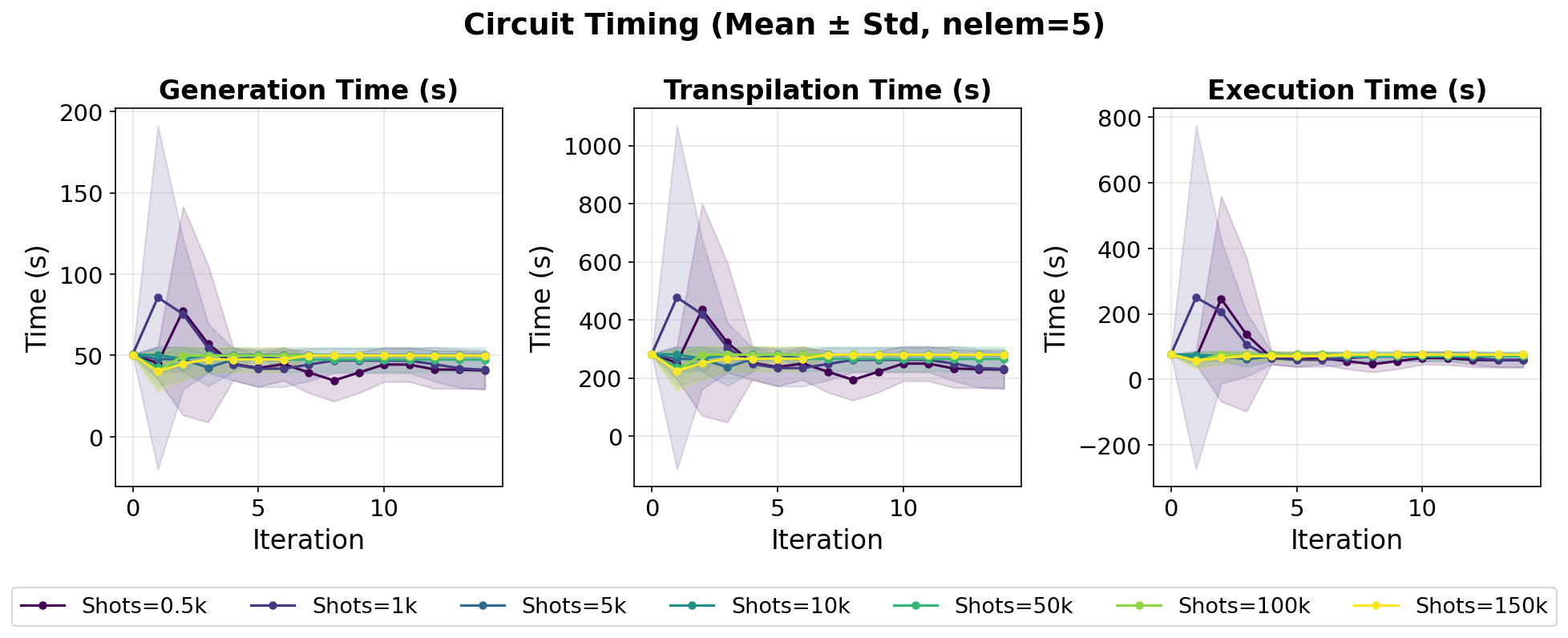}
\caption{Circuit timing/cost trend per iteration, highlighting additional workflow overhead associated with quantum-circuit generation, transpilation, execution and reconstruction. Bands indicate min/max trial results.}
\label{fig:circuit-timing}
\end{figure}

\begin{figure}[ht!]
\centering
\includegraphics[width=0.99\columnwidth]{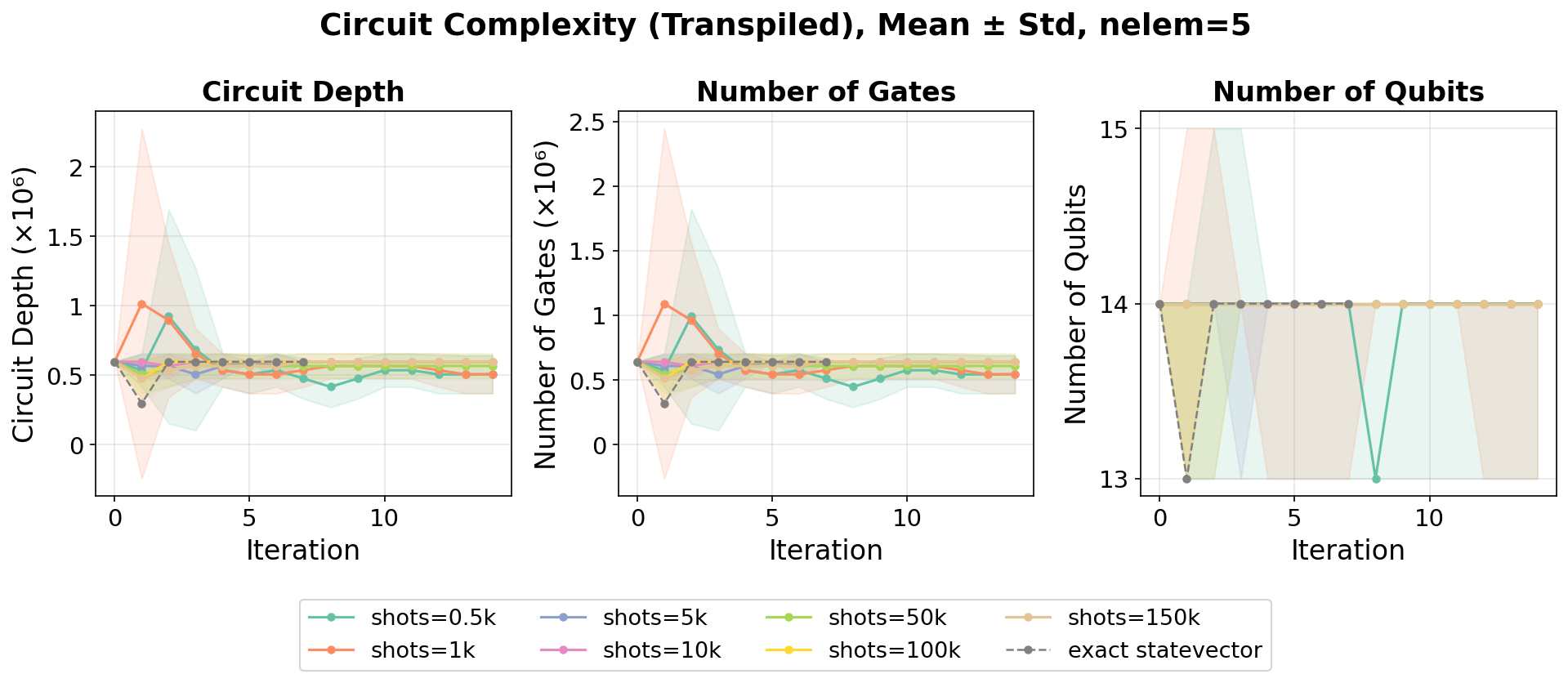}
\caption{HHL circuit complexity for the 1D nozzle problem over iterations and for different shot counts and using the statistical mean over all trials.}
\label{fig:circuit_complexity}
\end{figure}

The breakdown of the timing of the circuit for the three steps involved in the solver, namely, circuit generation, transpilation, and execution, is presented in~\hfigref{fig:circuit-timing}. What is apparent from this figure is that the number of shots does not affect much the simulation cost, which is a favorable result that supports the collapse of the measurement probability to the final results with little effort. In order to understand the reason behind this observation we also looked at the circuit complexity based on the number of qubits, gates, and depth of the circuit and plotted the results in~\hfigref{fig:circuit_complexity}. This figure is plotted for one trial only for illustrative purposes, but it also shows a trend of convergence in terms of the circuit complexity as we march forward in time using the iterative solver. 


\begin{figure}[ht!]
\centering
\includegraphics[width=0.5\columnwidth]{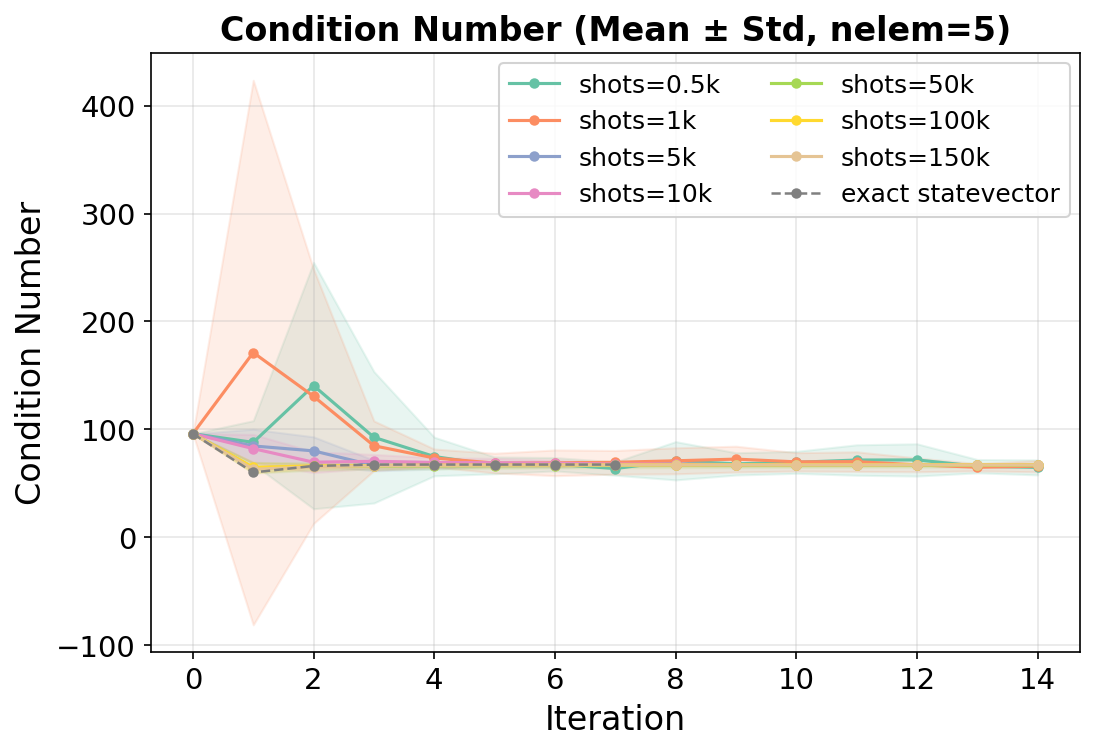}
\caption{Condition number variation for the system matrix $A$ over iterations for the 1D Nozzle problem and with different shot counts and using statistical mean of the 10 trial runs. This is in the case of using HHL baseline algorithm.}
\label{fig:1d-condition}
\end{figure}

Based on the theoretical analysis of the \bff{HHL} algorithm, it is known that the speed/cost and scaling of this algorithm are directly proportional to the sparsity and the condition number $\kappa$ of the matrix of the system $A$. Investigating the properties of the matrix $A$ we were able to see the reason behind the convergence of the cost of the \bff{HHL} algorithm in relation to $\kappa$ as presented in~\hfigref{fig:1d-condition}. The conclusion is that after the initial few iterations, when the initial solution was far from the converged solution the condition number of the matrix was relatively high $O(100)$ and as we progressed in time the matrix form stabilized and hence the condition number converged to $O(10)$, which resulted in saturation of the circuit cost and complexity. 

Finally,~\hfigref{fig:circuit_complexity} also indicates that the un-optimized \bff{HHL} algorithm requires a very large circuit size in terms of gates and depth $\sim 700k$ gates which prevented us from scaling this problem to larger number of problem sizes based on $N_{elem}$. This is mainly attributed to the cost blowup of the standard \bff{QPE} block of the \bff{HHL} as we discussed in~\secref{sec:lugo_algorithm}. In the NISQ era, the asymptotic bound in~\heqref{eq:hhl-scaling} is dominated by the controlled $U^{2^k}$ unrolling required by \textbf{QPE} and by the Hermitization-induced doubling of the system. The constants from
preprocessing therefore swamp the $\log N$ factor in the regime accessible to
current hardware.

\subsubsection{CFL sweep study and condition number effects}
\label{sec:cfl-sweep}
%
It was shown in the previous section that the \bff{HHL} algorithm is highly sensitive to the condition number of the matrix $A$ and based on our benchmark problem, the matrix condition number should be on the order of $\kappa(A) \sim O(10^2)$ for the algorithm to provide an acceptable turnaround time in order of minutes instead of hours. In this section, we conducted a \bff{CFL} sweep to understand how the size of the time-step $\Delta t$ influences $\kappa(A)$ and hence the performance of the \bff{HHL} algorithm in terms of precision and robustness. The tested \bff{CFL} values were 1, 5, 10, 25 and 1e10, with repeated trials and the same setting as in the shot-based study, but the number of shots was fixed to 150k. 

\begin{figure}[ht!]
\centering
\includegraphics[width=0.7\columnwidth]{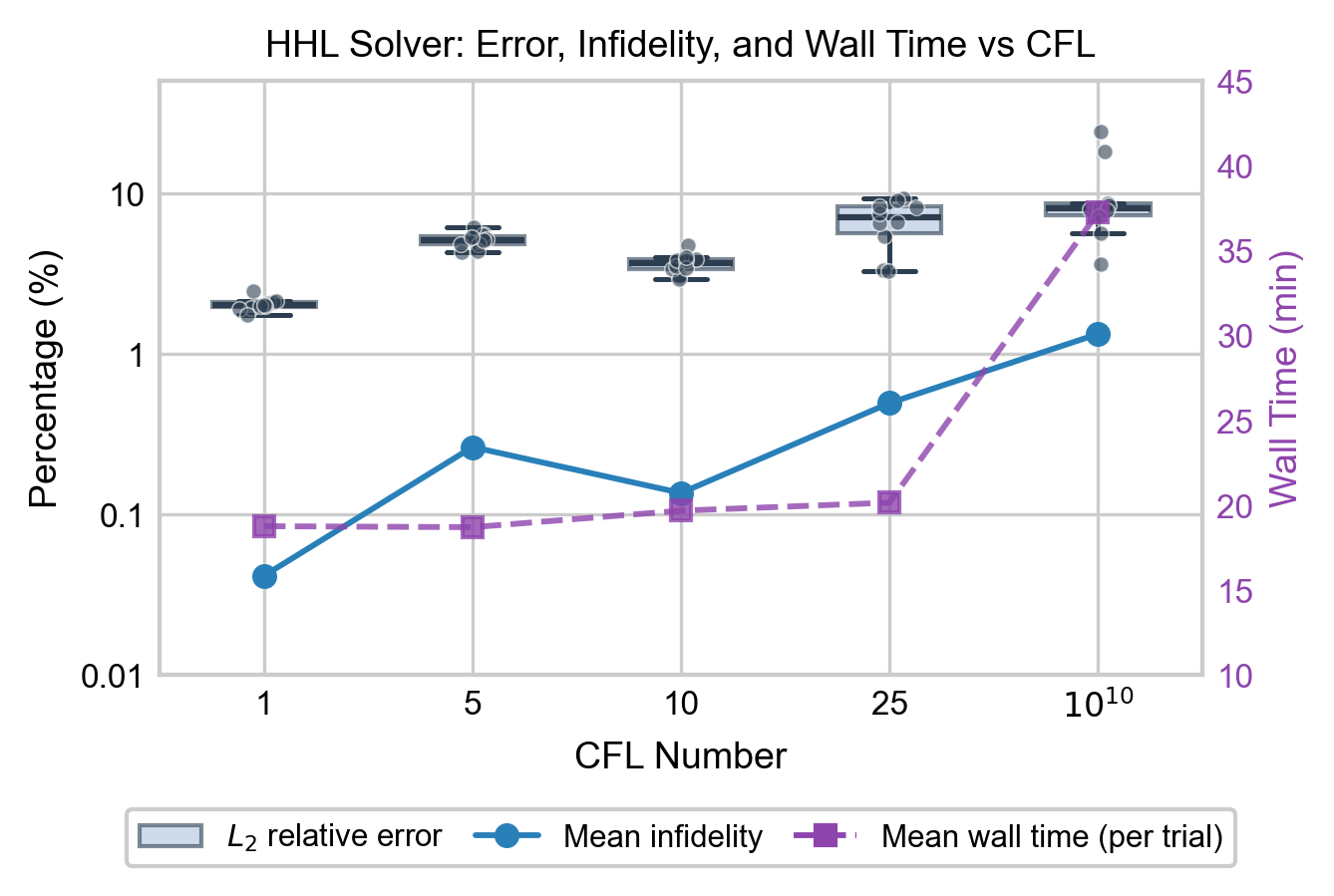}
\caption{CFL sweep results, including error and stability trends across repeated trials for the 1D Nozzle problem.}
\label{fig:nozzle-cfl-summary}
\end{figure}

As \bff{CFL} increases, we found that the time-derivative contribution $(a_q/\Delta t)I$ weakens relative to the flux Jacobian $J=\partial R/\partial Q$, and the effective linear system becomes less diagonally-dominant, especially for the initial few iterations. In our data, this trend appears as a systematic increase in $\kappa(A)$ from low-\bff{CFL} to high-\bff{CFL} cases, as can be seen in~\htablref{table:cfl_kappa} for the first and last iteration.
\begin{table}[ht!]
\caption{Condition numbers for two iterations in relation to the CFL number.} 
\centering 
\begin{tabular}{l c c}
CFL & $\kappa(A)$-iter 0 & $\kappa(A)$-iter 14\\
\hline
1 & 7.1 & 7.2 \\
\hline
5 & 30.4 & 27.1 \\
\hline
10 & 48.1 & 39.9 \\
\hline
25 & 69.9 & 53.6 \\
\hline
1e10 & 96.0 & 67.2\\
\hline
\end{tabular}
\label{table:cfl_kappa}
\end{table}%
The practical consequence is that the solution error and the trial-to-trial spread grows with increasing \bff{CFL}, even when the circuit-level fidelity remains high. This can be clearly seen from the data in~\htablref{table:cfl_sweep_l2err} and~\hfigref{fig:nozzle-cfl-summary}. The best overall balance in this sweep is achieved at lower \bff{CFL}, where both the mean error and the variance are the smallest. At the highest (\bff{CFL} = 1e10), the accuracy degradation and the increase in runtime are observed, indicating that aggressive pseudo-time \bff{CFL} is not beneficial for this \bff{HHL}-driven iterative algorithm which is mainly attributed to the matrix condition number. On the other hand, for unsteady simulations where the physical $\Delta t$ is not very high due to the physical constraints of the system, the condition number of the implicit time-stepping linear system matrix might be in the favorable range for \bff{HHL} to work efficiently in terms of accuracy, robustness, and speed. 

\begin{figure}[ht!]
\centering
\includegraphics[width=0.7\columnwidth]{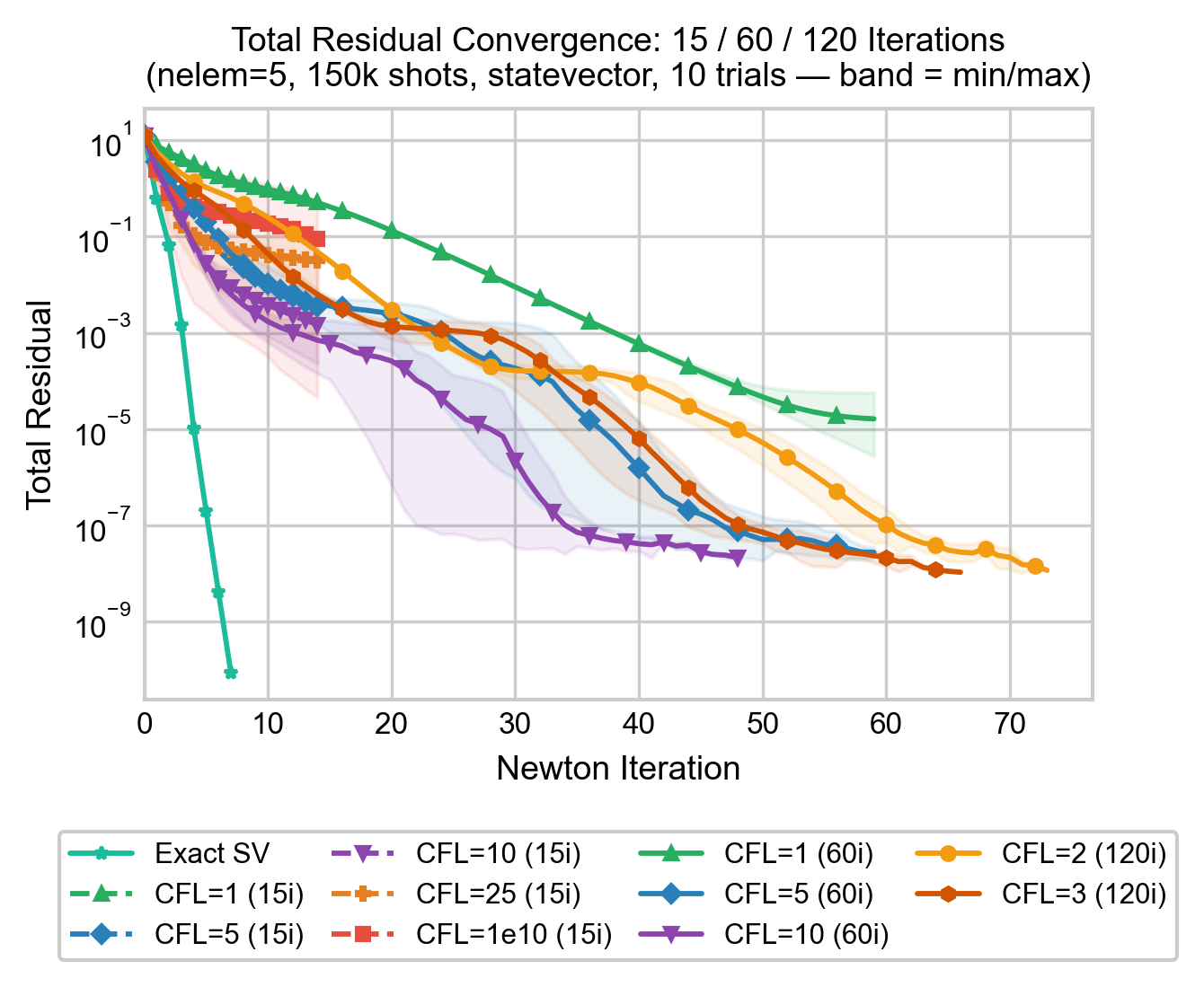}
\caption{Total residuals evolution during linear solver iterations for CFL sweep cases, with larger maximum iteration number. This illustrates the effect of the CFL number on the convergence.}
\label{fig:noz-resid_conv_alliters}
\end{figure}

In addition, by investigating~\hfigref{fig:noz-resid_conv_alliters}, it is apparent that the variability between trials increases with an increase in \bff{CFL} number. In future work, the idea of starting with a small \bff{CFL} and then increasing it in future iterations could be investigated using a scaling procedure dependent on how much convergence is achieved from one iteration to the other, as is routinely done for such problems in \bff{CFD}.

\begin{table}[ht!]
\caption{Final-iteration (iter $14$), statistics of $L_2$ relative error and \bff{HHL} fidelity, and wall time, over $10$ trials} 
\centering 
\begin{tabular}{l c c c c c}
CFL & L2 Error (mean) & L2 Error (std) & L2 Error (range) & Fidelity (mean) & Wall Time (mean) \\
\hline
1 & $2.0\%$ & $0.2\%$ & $1.7-2.4\%$ & 0.99959 & 18.8 min \\
\hline
5 & $5.1\%$ & $0.5\%$ & $4.3-6.2\%$ & 0.99738 & 18.7 min \\
\hline
10 & $3.6\%$ & $0.5\%$ & $2.9-4.7\%$ & 0.99864 & 19.7 min \\
\hline
25 & $6.7\%$ & $2.1\%$ & $3.3-9.2\%$ & 0.99508 & 20.1 min \\
\hline
1e10 & $10.0 \%$ & $5.9\%$ & $3.6-24.1 \%$ & 0.98673 & 37.2 min \\
\hline
\end{tabular}
\label{table:cfl_sweep_l2err}
\end{table}

\subsection{LuGo-enabled HHL results}
\label{sec:lugo-results}

The previous studies of~\secref{sec:hhl_results} identified circuit construction, not measurement noise, as the dominant
cost in our \textbf{HHL} \textbf{CFD} pipeline. The classical solver converged
in $\sim 3$ iterations and the noise-free \textbf{HHL} ``exact
statevector'' run reached the same residual floor in $\sim 8$ iterations
(~\hfigref{fig:nozzle-residual-history}), however each \textbf{HHL} iteration spent
$\mathcal{O}(10^{2})$ seconds inside Qiskit's standard \textbf{QPE}
construction, generating a transpiled circuit of $\sim$ 700k
gates. Throughout the shot sweep, the per-iteration cost was effectively
independent of the shot count (~\hfigref{fig:circuit-timing}), confirming that
construction overhead, rather than execution, is the bottleneck. The \bff{LuGo}~\cite{ornl-lugo} algorithm is designed to address this bottleneck. Therefore, in this section, we performed the same simulations for the 1D Nozzle problem with the \bff{QPE} block generated by \bff{LuGo} and held all the other parameters ($N_{\text{elem}}=5$, $N_{h}=32$, 150k shots,
statevector backend, 10 trials) of the experiment fixed.

\begin{figure}[ht!]
\begin{center}
\begin{subfigure}[h]{0.48\textwidth}
    \includegraphics[width=0.95\columnwidth]{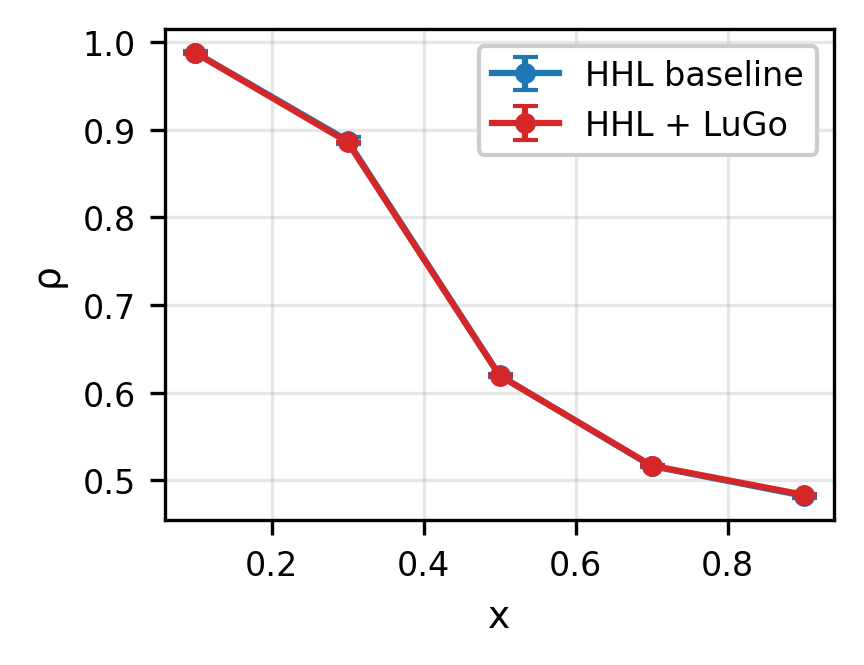}
    \caption{Density}
\end{subfigure}\,
\begin{subfigure}[h]{0.48\textwidth}
    \includegraphics[width=0.95\columnwidth]{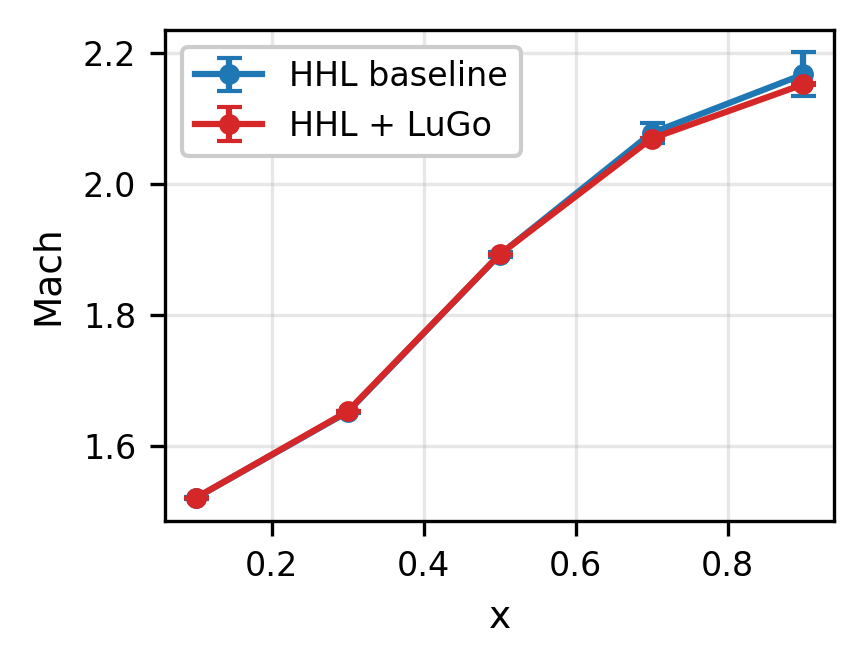}
    \caption{Mach number}
\end{subfigure}
\end{center}
\caption{Comparison of the final solution values using baseline HHL and LuGo-enabled HHL for the 1D Nozzle problem.}
\label{fig:lugo_hhl_final_sol}
\end{figure}

\begin{figure}[ht!]
\centering
\includegraphics[width=0.8\columnwidth]{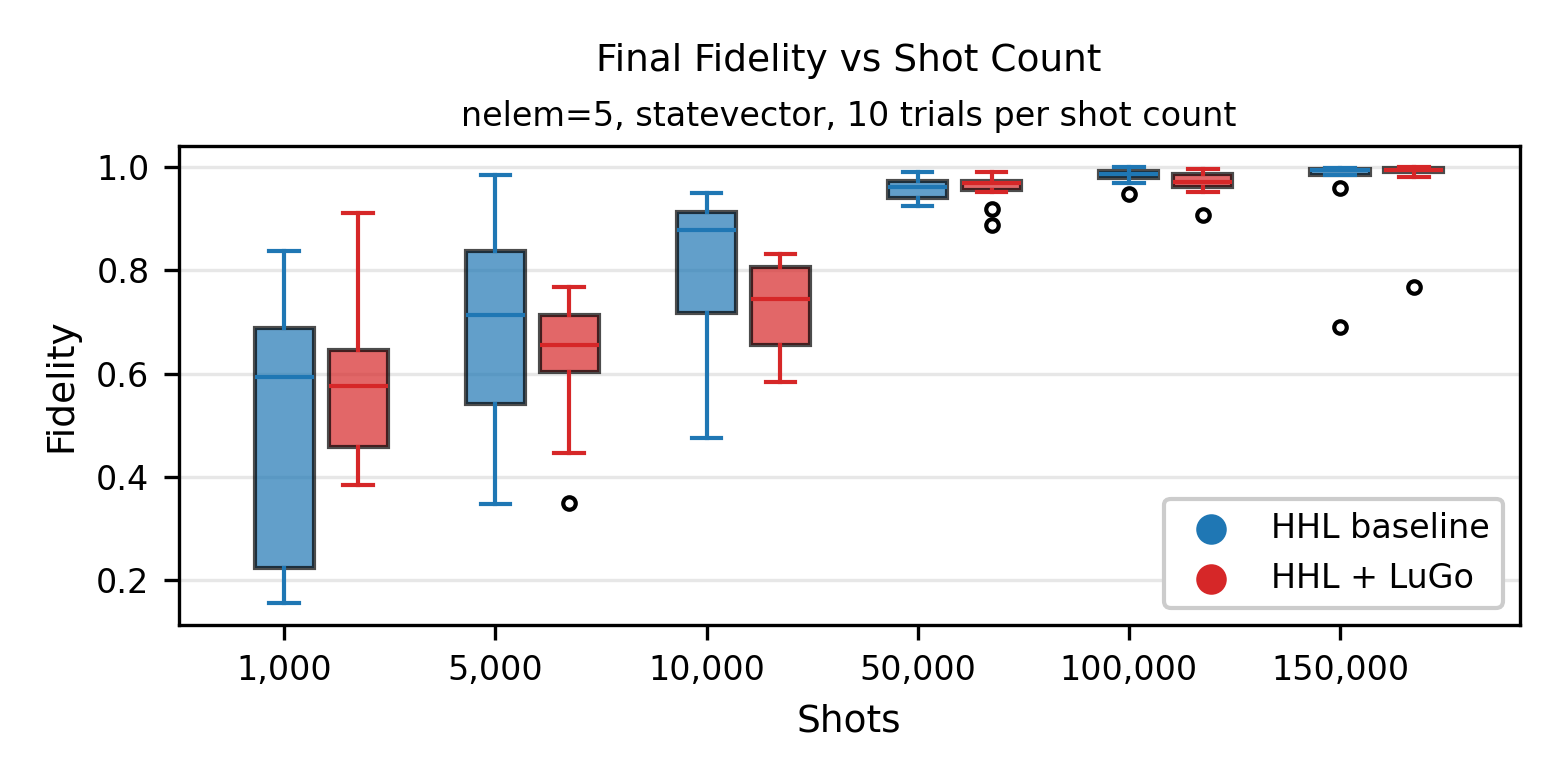}
\caption{Comparison of the fidelity using both baseline HHL and LuGo-enabled HHL for the 1D Nozzle problem.}
\label{fig:lugo_hhl_fidelity}
\end{figure}

Using the noise-free statevector backend, the \bff{LuGo-enabled} \bff{HHL}
solver converges to the same flow field as the baseline run. The final
density and Mach number profiles overlap as can be seen in~\hfigref{fig:lugo_hhl_final_sol}. In addition, the run-to-run fidelity is
indistinguishable from the baseline across all six shot counts used
($10^{3}$ to $1.5\!\times\!10^{5}$,~\hfigref{fig:lugo_hhl_fidelity}).
This matches the results demonstrated by Lu et al.~\cite{ornl-lugo} of zero fidelity loss on idealized backends and confirms that the per-iteration speedups we
report below come from a cheaper construction of the same quantum
operation, not from any approximation of it.

\begin{figure}[ht!]
\centering
    \includegraphics[width=0.6\textwidth]{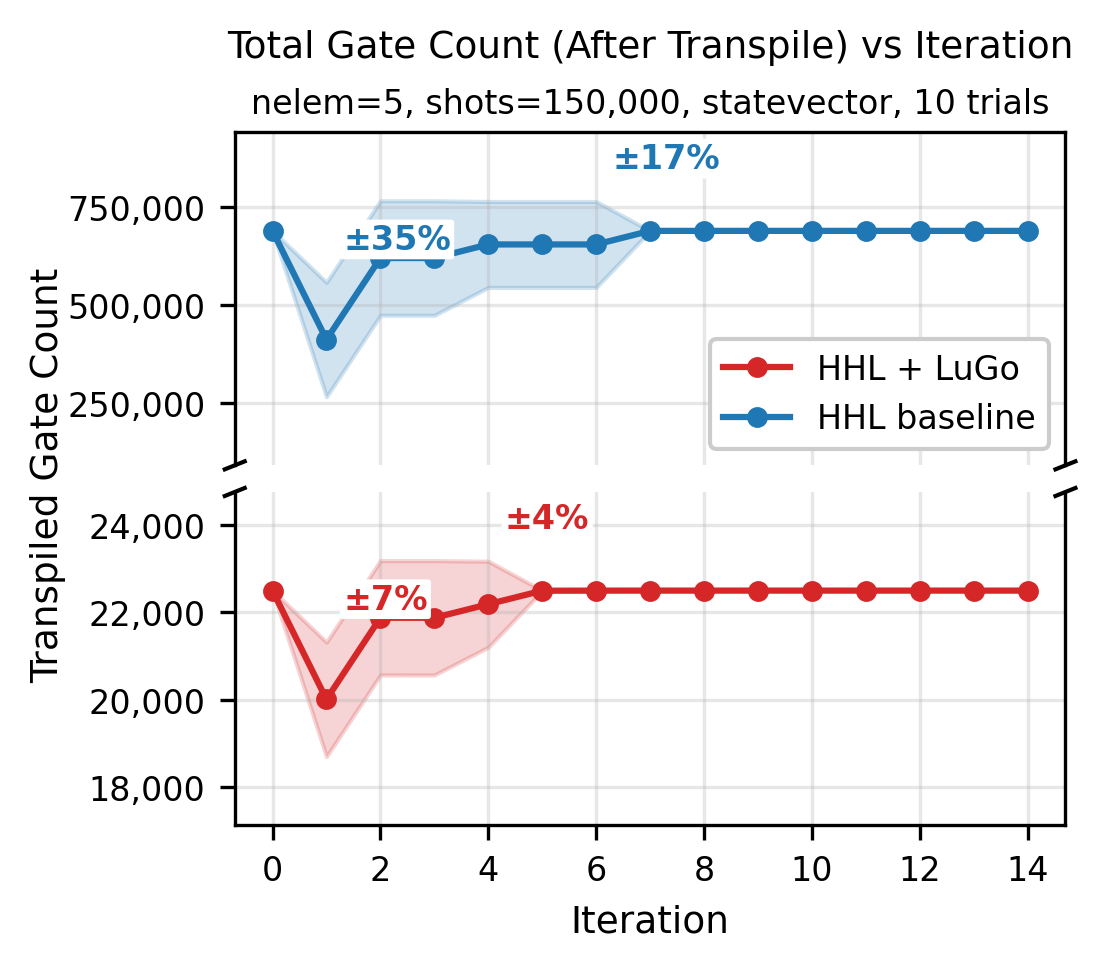} 
\caption{Comparison of circuit complexity in terms of the gate counts, for the 1D nozzle
  benchmark, between standard HHL baseline and LuGo-generated QPE variant per iteration. For this comparison, we fixed the following parameters ($N_{\text{elem}}=5$, 150k shots, statevector backend, 10 trials). The band shows $\pm 1$ standard deviation across trials.}
 \label{fig:hhl_vs_lugo_gates}
\end{figure}

In the current 1D Nozzle problem setup with ($N_{\text{elem}}=5$, $N_{h}=32$, $n_{t}\!\approx\!8$),
\bff{LuGo} reduces the transpiled circuit depth from $\sim$ 7$\times$10$^5$ to $\sim\!2.2\!\times\!10^{4}$ and the total gate count by a comparable factor. This is in agreement with the reduction in \bff{QPE} construction-cost $\mathcal{O}(2^{k}) \to \mathcal{O}(k)$ predicted by Eq.~\eqref{eq:lugo-uj} and reported as $\sim\!31\times$ for the $2^{6}\!\times\!2^{6}$ matrices in the original \bff{LuGo} benchmark~\cite{ornl-lugo}. End-to-end, the per-iteration wall time drops by $\approx 38\times$ for circuit generation plus transpilation and by $\approx 27\times$ for execution. Crucially, the reduction is roughly uniform across the shot sweep at every shot count tested, and the wall time per trial (circuit generation, transpilation, and execution summed over the 15 iterations) collapses from $5\!\times\!10^{3}\,\text{--}\,10^{4}$~s to $\sim 180$~s, producing the $28\times\,\text{--}\,56\times$ end-to-end speedups summarized in~\htablref{tab:shot-scaling-summary}. These speed-ups are end-to-end and the circuit generation time of \bff{LuGo} includes its classical work, in which each matrix power $U^{2^j}$ is formed and decomposed classically. As noted in~\secref{sec:custom-transpilation}, at this problem size that classical step alone costs at least as much as solving the linear system directly, so the speed-ups compare two constructions of the same \bff{HHL} circuit and do not necessarily indicate advantage over classical solvers. We can also see that the variance gets tighter with the \bff{LuGo} algorithm, i.e., the shaded trial-to-trial bands in ~\hfigsref{fig:hhl_vs_lugo_gates}{fig:lugo-runtime} are visibly narrower for \bff{LuGo} than for the baseline once $\kappa(A)$ stabilizes, consistent with the $\kappa$ circuit-cost coupling discussed in~\secref{sec:hhl_results}.

\begin{table}[ht!]
  \centering
  \caption{Shot scaling summary for the HHL and LuGo using the 1D Nozzle problem. This table shows the accuracy, cost \& speedup results for total of 15 iterations. Wall time is the sum of circuit generation, transpilation, and execution time over the 15 iterations of one trial.}
  \label{tab:shot-scaling-summary}
  \begin{tabular}{|r|r|r|r|r|r|}
    \hline
    & \multicolumn{2}{c|}{HHL baseline} & \multicolumn{2}{c|}{HHL + LuGo} & \\
    
    Shots & L2 error & Wall time (s) & L2 error & Wall time (s) & Speedup (LuGo) \\
    \hline
    1,000   & $1.05 \times 10^{-1}$ &  5,764 & $7.97 \times 10^{-2}$ & 182 & $32\times$ \\
    5,000   & $1.41 \times 10^{-1}$ & 10,365 & $7.97 \times 10^{-3}$ & 185 & $56\times$ \\
    10,000  & $9.89 \times 10^{-3}$ &  5,638 & $4.28 \times 10^{-3}$ & 186 & $30\times$ \\
    50,000  & $3.14 \times 10^{-3}$ &  5,425 & $1.82 \times 10^{-3}$ & 187 & $29\times$ \\
    100,000 & $1.52 \times 10^{-2}$ &  5,287 & $6.20 \times 10^{-3}$ & 189 & $28\times$ \\
    150,000 & $5.96 \times 10^{-3}$ &  5,370 & $6.06 \times 10^{-4}$ & 180 & $30\times$ \\
    \hline
  \end{tabular}
\end{table}

Moreover, the motivation for adopting \textbf{LuGo} is not the speedup at
$N_{\text{elem}}=5$ alone, but the ability to generate circuits as the
mesh refines in reasonable time. The size of the Hermitian-padded system grows as
$N_{h} = 2^{m}$ with $m = \lceil \log_{2}(2 \cdot 3\, N_{\text{elem}})\rceil$,
which drives the width of the clock-register $n_{t}$ and therefore the
growth $\mathcal{O}(2^{n_{t}})$ of the standard \textbf{QPE} construction.
Precisely, for $N_{\text{elem}} \in \{5, 11, 21, 42, 85\}$ the working size increases
$N_{h} \in \{32, 64, 128, 256, 512\} = \{2^{5}, 2^{6}, 2^{7}, 2^{8}, 2^9\}$. With the
standard construction, circuit generation becomes impractical (taking multiple hours
for $N_{h}=2^{6}$) while with
\bff{LuGo} the $N_{h}=2^{9}$ ($N_{\text{elem}}=85$)
circuit can be generated in $\sim 3.3\times 10^{3}$ s.

In this paper, \textbf{LuGo} is validated end-to-end within the iterative loop at $N_{\text{elem}}=5$. For larger problem sizes, only  circuit generation is reported, see also~\secref{sec:custom-transpilation}. Running the full iterative loop at $N_{elem} > 5$ is left for future work.

\begin{figure}[ht!]
\centering
\includegraphics[width=0.99\columnwidth]{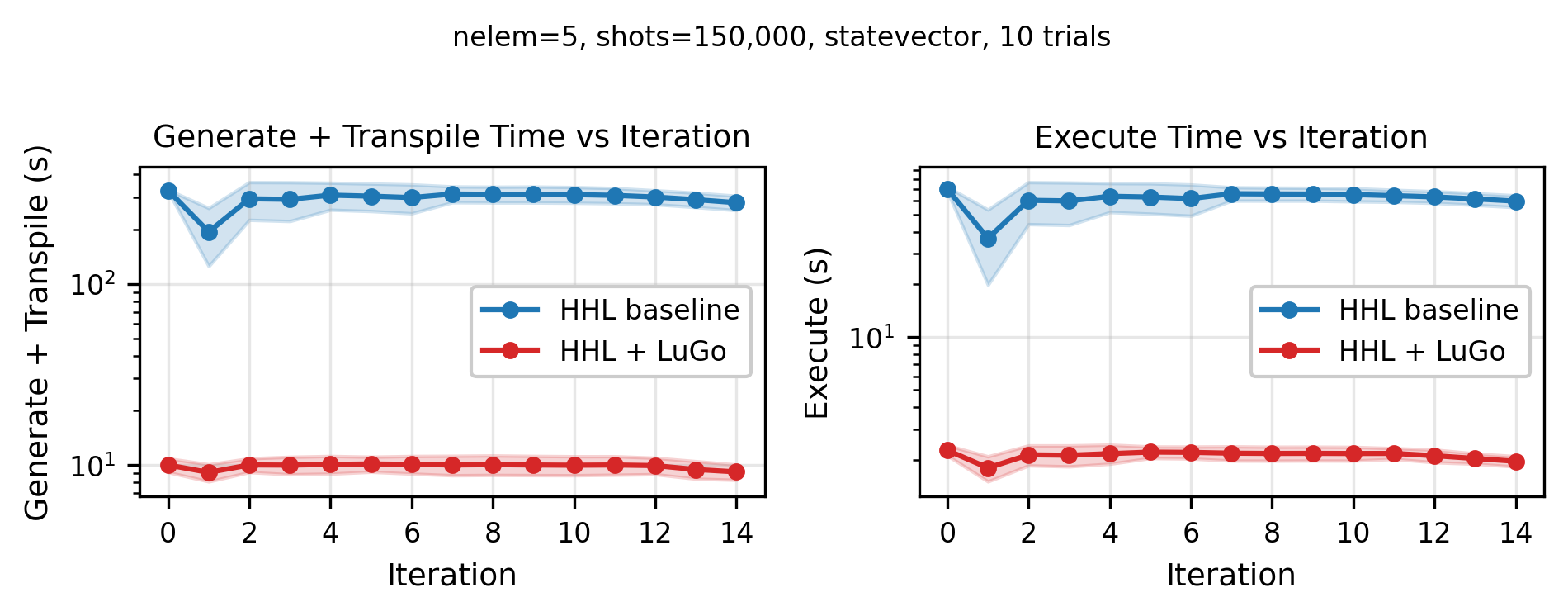}
\caption{Comparison of wall time per iteration for circuit generation plus
  transpilation (left) and circuit execution (right) for the baseline HHL and the LuGo-enabled one using the 1D Nozzle problem. For this comparison, we fixed the following parameters ($N_{\text{elem}}=5$, 150k shots, statevector backend, 10 trials). The band shows $\pm 1$ standard deviation across trials.}
\label{fig:lugo-runtime}
\end{figure}

\subsection{Comparability \& Evolving Software Stacks}
\label{sec:software-stacks}
\input{4-software-stacks}

\subsection{Limits of Circuit Compression for Real Backends}
\label{sec:custom-transpilation}
\input{4-custom-transpilation}

\section{Conclusion}
\label{sec:conclusion}
\input{5-conclusion.tex}

\section*{Acknowledgments}
The authors acknowledge the collaboration support of the GE Aerospace Research and Oak Ridge National Laboratory teams involved in the quantum-CFD benchmark studies. 

An award of computer time was provided by the QUEST program. This research used resources of the Oak Ridge Leadership Computing Facility at the Oak Ridge National Laboratory, which is supported by the Advanced Scientific Computing Research programs in the Office of Science of the U.S. Department of Energy under Contract No. DE-AC05-00OR22725. 

The authors acknowledge the use of AI automation tools as a coding assistant, to aid generation of figures and tables from results data, and in drafting/proof-reading some sections of the paper. In addition, AI tools have been used to aid the custom circuit transpilation study.

\bibliography{0-ref}

\end{document}

%% file: 2-intro.tex
Recent progress in quantum hardware, software, and algorithm design has renewed interest in whether quantum computing can eventually contribute to high-value engineering simulation~\cite{giviQuantumSpeedupAeroscience2020,morales2024quantum}. 
Many government agencies~\cite{darpa-qbi} and industrial companies~\cite{lapworth2022hybrid,jennings2026endtoend,surana2025variational}
have also started quantum initiatives to assess and evaluate the readiness of quantum computing to accelerate scientific computing applications in many disciplines. 
Computational fluid dynamics (CFD) is a natural area for this discussion because many CFD workflows are dominated by repeated large linear solves, nonlinear iteration, and multiscale resolution demands that remain expensive even on modern classical platforms. At the same time, CFD is also a domain where reliability, interpretability, and numerical robustness matter as much as raw computational cost. For that reason, any assessment of quantum methods for CFD must be grounded in practical benchmark problems rather than in asymptotic complexity arguments alone.

The focus of this paper is the benchmarking of quantum linear system algorithms (QLSAs)~\cite{morales2024quantum} for CFD from an industrial perspective. Our interest is not limited to whether a quantum algorithm can solve a small linear system, but whether its behavior can be interpreted in a way that is relevant to future engineering workflows. That requires examining how the algorithm interacts with discretized governing equations, iterative solver structure, matrix conditioning, sampling overhead, and hardware noise. In this setting, the Harrow--Hassidim--Lloyd (HHL) algorithm~\cite{hhl} serves as a useful reference method because it is one of the most established quantum approaches for solving linear systems of equations and provides a concrete basis for studying both opportunity and limitation. We therefore use HHL as the main benchmark algorithm in this work, while also situating LuGo as an optimization path for QPE-heavy circuits~\cite{ornl-lugo}. 

\subsection{Barriers to Utility}
\label{sec:utility-barriers}
From an industrial CFD point of view, the central issue is utility. A method may be theoretically appealing and still fall short of practical relevance if it requires excessive preprocessing, produces outputs that are difficult to recover as classical fields, or becomes unstable under noisy execution. Quantum linear solvers clearly highlight this tension. Their promise is tied to favorable scaling under specific assumptions, yet real CFD applications impose additional requirements: matrices may be non-Hermitian, conditioning may be unfavorable, and the desired output is typically a physically interpretable solution vector or field quantity rather than only a compact observable. These constraints shift the benchmarking objective to questions of fidelity, convergence, repeatability, and resource growth.

To explore these issues in a controlled setting, we consider a 1D supersonic divergent nozzle problem governed by the Euler equations. This benchmark is intentionally modest in dimension, but it retains several of the numerical features that matter for a meaningful solver study: conservation-law structure, nonlinear coupling, implicit update requirements, and physically interpretable outputs. It therefore provides a useful bridge between simplified algorithm demonstrations and the broader challenges associated with realistic CFD workloads.

\subsection{Related Work}
\label{sec:related-work}
\input{2-intro-related}

\subsection{Objectives of this paper}
\label{sec:objectives}
The main objective of this paper is to assess the current state of the art with respect to QLSA and the utilization and impact of these algorithms for CFD. We identify key-bottlenecks and performance hurdles in terms of state preparation and extraction, circuit construction and optimization, circuit complexity, and performance in iterative CFD processes. In addition, we perform a comparative study on the relative performance of two QLSA approaches, the baseline HHL algorithm and its LuGo-optimized variant, for the supersonic flow inside a divergent 1D nozzle. This problem is modeled using the 1D Euler equations with source term to account for area change. The nonlinearity inherent in Euler equations provides us with a practical but still relatively simple (1D) problem to allow the reader to focus on the algorithm characteristics rather than problem complexity. This approach is consistent with the technology-roadmap philosophy advocated by long-range planning efforts for computational aerosciences~\cite{slotnickCFDVision20302014,giviQuantumSpeedupAeroscience2020}, where clearly defined benchmarks and capability milestones are considered essential for guiding investment in novel computing methods. Finally, we examine how the rapid evolution of the quantum software stack affects the reproducibility and comparability of such benchmarks.

%% file: 2-intro-related.tex
The closest prior art to this study with application to aerospace is a program at \textit{Rolls-Royce}, led by Lapworth, that since 2022 has placed quantum linear solvers inside the
non-linear iteration of an incompressible CFD code. This is the same hybrid
structure as~\hfigref{fig:hybrid_classical_quantum}. Its ten
papers~\cite{lapworth2022hybrid,lapworth2022implicit,lapworth2024lqles,%
lapworth2024qsvt,patterson2025measurement,lapworth2025preconditioned,%
alonsolinaje2026dataloading,goldfriend2026chebyshev,lapworth2026success,%
lapworth2026sparse} move from HHL in a SIMPLE pressure-correction loop and in a coupled implicit solver to QSVT, and then,
with Riverlane, Xanadu and Classiq, to readout, preconditioning, data
loading and polynomial approximation. Every result in that line is either an
error-free emulation or a fault-tolerant resource estimate --- none was or could be run on
quantum hardware, and none samples the solver output with finite shots inside
the CFD loop. The program's best-known
demonstration, a 39-qubit CFD circuit 10 million layers deep, was a GPU
simulation~\cite{nvidia2023rrclassiq}. Its first planned hardware step is a
2026 agreement built around Quantinuum's Helios
system~\cite{riverlane2026quantinuum}. This illustrates the challenges, shared with the present work, of deploying quantum algorithms for CFD on today's NISQ hardware. 

With PsiQuantum, \textit{Airbus} has published an
end-to-end cost analysis of a fault-tolerant flow solver, a
Carleman-embedded incompressible lattice Boltzmann
algorithm~\cite{jennings2026endtoend}. The authors name four obstacles to
advantage: Carleman convergence, time-stepping requirements, condition-number
scaling and data extraction. A
companion paper adds walls, inlets, outlets and forcing to the algorithm,
with a classical numerical study of the lid-driven cavity and the flow past
a cylinder~\cite{jennings2026qlbm}. The Quantum Solvers category of the 2024
Airbus and BMW Group Quantum Computing Challenge was won by a University of
Hamburg hybrid quantum-classical approach to equations for minimizing
aircraft noise and maximizing aerodynamic efficiency~\cite{airbus2024bmwchallenge}.

The RTX Technology Research Center, part of the parent company
of \textit{Pratt \& Whitney}, built VQLS into a variational framework for
PDE-constrained design optimization~\cite{surana2025variational}. It later
extended the framework to nonlinear PDEs through Carleman
linearization~\cite{gnanasekaran2024nonlinear}. With the U.S. Naval Research
Laboratory and SRI, it developed data-loading constructions for
Carleman-linearized lattice Boltzmann systems~\cite{demirdjian2026dataloading}.
\textit{Raytheon BBN} co-authored the Carleman-linearization algorithm for dissipative
nonlinear equations on which much of this work builds~\cite{liu2021efficient}.

Our study differs from all of these in three ways: a compressible, nonlinear Euler case with an implicit Newton update, trial-repeated finite-shot statistics, and an assessment of the optimized circuits against current IBM quantum devices.

%% file: 4-software-stacks.tex
Quantum computing is a rapidly evolving field with a continuously evolving software stack. These continuous developments and updates of the quantum software and available tools and APIs, have a direct impact on the runtime performance and benchmarking of quantum algorithms. Examples include the efficient conversion of high-level programmatic constructs to low-level gate sequences, more efficient low-level universal gates to specific hardware gate sets, and faster execution of the circuit on vendor simulators. Real hardware runs also improve in speed over time, with older machines permanently moved offline. These changes can also affect the fidelity of the results. The portions of the workflow which are performed on classical hardware, such as circuit construction, transpilation, and simulator runs, are also impacted by the performance of the classical nodes. Thus tracking results over time via reproduction of experiments is difficult if not impossible. \textit{Comparability} of results via tight tracking of the above environmental variables such as library versions, CPU and QPU model numbers, is thus how utility will be tracked.

\begin{figure}[htbp]
\centering
\includegraphics[width=0.95\textwidth]{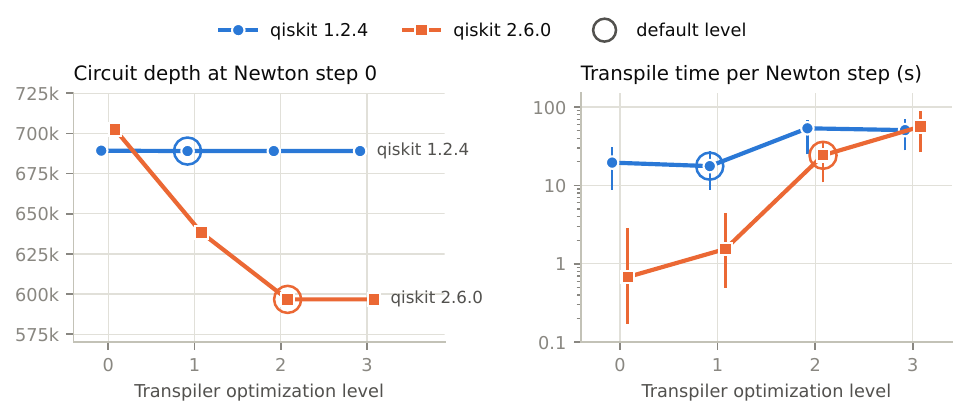}
\caption{Transpiled HHL circuit depth at Newton step 0 (left) and transpile
time per Newton step (right) against optimization level, $\mathbf{N_{elem}=5}$, 14 qubits. Right: mean
and range over the run's 8 Newton steps.}
\label{fig:qiskit-optlevel-hhl}
\end{figure}

We conducted transpilation and execution runs approximately one year apart, using Qiskit from the 1.x and 2.x generations against the circuit code produced by the FVM Euler solver using a library implementing the HHL algorithm using the same case as above (\secref{sec:nozzle_problem}). The optimization level provided as an argument to the transpiler controls to what extent effort should be taken to produce the most efficient executable circuit. As optimizing may be a time consuming process, the vendor may improve or alter default behaviors impacting performance, clouding results comparisons. For example, from Qiskit 1.2.4 to 2.6.0 the default level rises from 1 to 2, and the methods used for each level also differ. Figure~\ref{fig:qiskit-optlevel-hhl} shows the resulting impact on circuit depth and transpile time. 

The benefits of increased transpilation optimization are also dependent on the structure of the circuit in the case of HHL as well as the LuGo variation. This is because the circuits produced by these algorithms are long and stringy with depth on the order of number of gates limiting the options for localized optimizations. Parallelism via circuit manipulation and rewrite while maintaining respect for the original algorithm would then be needed and generally beyond off-the-shelf optimization techniques. The Qiskit transpiler provides a plugin framework for injecting custom transpilation steps which might be better informed of problem and/or circuit structure.

Towards improved comparability of results, we have taken a few steps including making code~\cite{fvm-euler-1d-solver, q8020-qls} and data~\cite{q8020-cfd-experiments} available in common repositories, decorated with a variety of metadata for preservation guided by FAIR principles~\cite{wilkinson2016fair, barker2022fair4rs}. The metadata captured~\cite{q8020-cfd-metautil} falls into several categories including:
\begin{itemize}
  \item \textit{experiment}: run identifiers, UTC timestamp, user and host;
  \item \textit{case}: problem definition (matrix, right-hand side, size);
  \item \textit{code}: algorithm, entry point, run arguments, library versions before and after the run;
  \item \textit{backend}: simulator or hardware, gate set, coupling map, calibration ($T_1$, $T_2$, gate and readout errors);
  \item \textit{artifacts}: gate counts, depth and optimization level through transpilation, build and run times;
  \item \textit{execution statistics}: start and end times, duration, exit status;
  \item \textit{results}: classical and quantum solutions, per-iteration data;
  \item \textit{analysis}: fidelity, $L_2$ error, residual.
\end{itemize}

Calibrations of quantum hardware can be frequent, occurring anywhere between hours and days apart. Qubits come online and offline impacting coupling topologies, and qubit coherency times and gate errors change. Any and all of these effects may be impactful, their retention important for understanding the results. Similarly the performance of classical nodes differs between experimenters and over time. 

Finally, quantum applications including the one studied in this paper are inherently classical-quantum hybrid in their workflows. In today's early adoption era, these compute resources are often not local, sometimes not collocated with each other. Workflow tools which are aware of the distributed and asynchronous nature of the tasks, which track the data and its runtime provenance, and which automate metadata gathering for both open and closed-box codes has been a valuable asset in our experimental toolkit.

%% file: 4-custom-transpilation.tex
In the case of HHL, the QPE and $\text{QPE}^{\dagger}$ steps perform unitary operations per ancilla clock qubit, with these clock qubits separate from the number of overall discretized system qubits. The QPE steps are the target of the LuGo algorithmic improvement~\cite{ornl-lugo}, and as shown in~\hfigref{fig:hhl_vs_lugo_gates} this improvement can produce circuits significantly smaller than base HHL for our case. However, LuGo as implemented with Qiskit still produces circuits too deep to execute reasonably on real quantum hardware even for small grids. Therefore any incremental improvement would be looked on favorably, even one only pertinent to the small-scale NISQ era. 

\begin{figure}[htbp]
\centering
\includegraphics[width=0.6\textwidth]{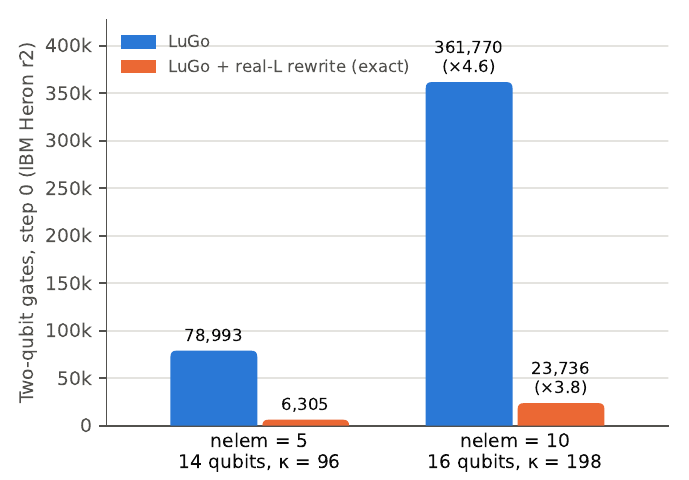}
\caption{Two-qubit gates in the first-Newton-step circuit at $N_{\text{elem}}=5$ and $10$, for LuGo and LuGo after the exact real-$L$ structured rewrite, transpiled with Qiskit 2.6 at optimization level 2 to IBM Heron r2. Doubling the mesh adds one system and one clock qubit; LuGo grows $4.6\times$ and the rewrite $3.8\times$.}
\label{fig:nelem-scaling}
\end{figure}

A focused circuit rewrite that reads only the stored circuit, with no access to the original CFD case, can reduce its depth. LuGo synthesizes each power $U^{2^j}$ of its QPE and $\text{QPE}^{\dagger}$, one block
per clock qubit, with Qiskit's Quantum Shannon Decomposition
(QSD)~\cite{ShendeBullockMarkov2006}\footnote{Ref.~\cite{ornl-lugo} calls this the
Peter--Weyl decomposition; its stored circuits match Qiskit's QSD in gate types and
qubits.}, and Qiskit then puts the clock control on every gate of it. The first step
of that QSD, a cosine-sine decomposition of $U^{2^j}$, computes the factor the rewrite
needs to rebuild the blocks more efficiently. The rewrite takes $U$ and the clock size as inputs; the LuGo QPE has one controlled power $U^{2^j}$ per clock qubit, 8 at $N_{\text{elem}}=5$. The rewrite expresses each as $U^{2^j} = L\,R^{2^j}L^{\dagger}$, where $L$ is the change of basis to the singular vectors of $A$~\cite{hhl}, with $L$ real as $A$ is real. In that basis $U$ is a set of independent plane rotations, one per singular value of $A$ (16 at $N_{\text{elem}}=5$), collected in $R = L^{\dagger}UL$ where one $L$ serves every block. A power $2^j$ only multiplies each rotation angle by $2^j$~\cite{Cirstoiu2020VFF,Filip2024}, and since $L$ and $L^{\dagger}$ undo each other ($LL^{\dagger}=I$)~\cite{Barenco1995,Whitfield2011}, only $R^{2^j}$ needs the clock control resulting in 2-qubit gate savings. The clock Hadamards and $\text{QFT}^{\dagger}$ of the QPE are kept as stored. The
rewrite also replaces LuGo's 1/x rotation with a single uniformly controlled
RY~\cite{Mottonen2005QIC,Bergholm2005}, 256 CNOTs instead of 2{,}176. The saving holds as the problem grows: from $N_{\text{elem}}=5$ to $N_{\text{elem}}=10$, which adds one system and one clock qubit, LuGo's two-qubit gate count on IBM Heron r2 grows $4.6\times$ and the exact rewrite's $3.8\times$, so the saving rises from $12.5\times$ to $15.2\times$ as shown in~\hfigref{fig:nelem-scaling}.

\begin{figure}[htbp]
\centering
\includegraphics[width=\textwidth]{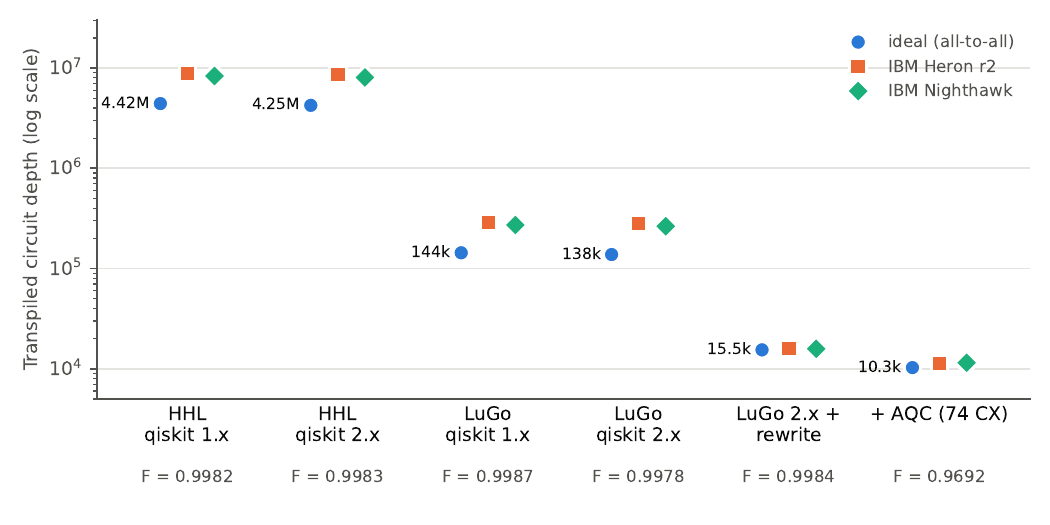}
\caption{Transpiled depth (log scale) of the first-Newton-step circuit, $N_{\text{elem}}=5$, 14 qubits: HHL and LuGo as built by Qiskit 1.x and 2.x, LuGo after the rewrite, and the rewrite with AQC at 74 CX. Every circuit is transpiled with Qiskit 2.6 at optimization level 2 to a hardware-ready 4-gate set but with varied qubit coupling maps --- an ideal all-to-all device, and IBM Heron r2 (heavy-hex) and IBM Nighthawk (square). $F$ is the median fidelity of the 150k-shot solution against the classical solve on the Aer simulator.}
\label{fig:custom-transpile}
\end{figure}

Like LuGo's own construction, which forms each matrix power and decomposes it, the rewrite's classical step costs at least as much as solving the system directly at this size, so this endeavor is about exploration of the circuit optimization opportunities and assessing the utility on real machines, not necessarily proposing a new quantum algorithm or approach. Unfortunately, the further optimized circuit with this custom transpilation is still too deep to execute on real quantum hardware in the NISQ era, even when additional techniques such as Approximate Quantum Compilation (AQC)~\cite{MaddenSimonetto2022} which reforms circuits within set gate budgets are employed to reduce circuit depth albeit at a cost in classical preparation time and in fidelity. Figure~\ref{fig:custom-transpile} shows the relative sizes of the circuits generated by baseline HHL, LuGo, and the incremental circuit improvements described above. Each code variation is transpiled against a hardware-ready 4-gate set for an idealized backend with all-to-all coupling, a 4-gate set with heavy-hex qubit topology (such as for IBM Heron-class quantum hardware), and a 4-gate set for a square lattice (such as IBM Nighthawk). While circuits are improved by the employed techniques, on real hardware the depth is still prohibitive. Runtime techniques to improve results such as Dynamical Decoupling and Pauli Twirling also failed to improve outcomes for these circuit sizes. 

%% file: 5-conclusion.tex
In this paper, we have investigated the application of quantum linear system algorithms (\bff{QLSAs}) in a typical \bff{CFD} work-cycle as a replacement for classical linear system solvers. We have compared the baseline \bff{HHL} algorithm with \bff{LuGo}, an optimized implementation of its QPE block. The benchmark used in this study is the 1D Nozzle problem with supersonic flow conditions. 

The results have shown valuable insights into the practical aspects of using these \bff{QLSAs} for \bff{CFD} in terms of solution fidelity, convergence behavior, reconstruction cost, and sensitivity to circuit depth and noise. It also demonstrated the speed-up introduced by the \bff{LuGo} algorithm, showing that such optimizations are necessary for the utilization of such a quantum algorithm in \bff{CFD} solvers. For the present benchmark, LuGo delivered end-to-end speed-ups of 28--56x over the baseline \bff{HHL} without any loss of accuracy or fidelity, and reduced the trial-to-trial variability. A structured rewrite of the \bff{LuGo QPE} circuit reduced the transpiled depth by roughly another order of magnitude, but even with approximate compilation and runtime error mitigation the circuit remained too deep to produce a usable result on current quantum hardware. 

\textit{Conditioning and precision set cost.} For the baseline \bff{HHL}, it was shown that the condition number of the system matrix plays an important role in determining the cost of the simulation validating the theoretical bounds of complexity for this algorithm. In an iterative \bff{CFD} solution procedure, the condition number $\kappa$ of the matrix $A$ stabilized after the first few iterations where we get closer to convergence and hence circuit construction cost, number of gates, and the depth also stabilized accordingly. We also found that by reducing the \bff{CFL} number $\kappa$ gets reduced and the behavior of \bff{HHL} improves in terms of cost and accuracy. This suggests that if used in a dual time-stepping approach or in an iterative implicit time-stepping framework where \bff{CFL} are relatively small compared to pseudo-time \bff{CFL} number, the condition number of the linear system matrix might be in the favorable range for \bff{HHL}. However, any conditioning that makes the quantum solve more affordable is bought classically.

\textit{Classical preparation can cost more than the solve it replaces.}
For a $65\times65$ cavity, Lapworth found that building the Pauli-string
decomposition for HHL's Hamiltonian simulation took about 30 times as long
as the full classical CFD solve and concluded that advantage at industrial scale ``is very likely to be reliant on classical supercomputing''~\cite{lapworth2022hybrid}. We found similar challenges. LuGo targeted both the circuit depth for improved execution as well as the time to construct the circuit and transpile, which of course are related. Parallelism was used to cut circuit preparation costs but any circuit improvements came at additional runtime cost. The \bff{LuGo} speed-ups reported in~\secref{sec:lugo-results} are end-to-end and include its classical construction, in which each matrix power $U^{2^j}$ is formed and decomposed classically. Since at this problem size that step alone costs at least as much as solving the system directly, they compare two constructions of the same \bff{HHL} circuit rather than indicating an advantage over classical solvers. In no case is the quantum linear solve the bottleneck in isolation. The bottleneck is the classical-quantum interface: preparing, encoding, conditioning and reading out the system. A credible benchmark therefore has to report those costs alongside fidelity and iteration counts.

\textit{Readout and post-selection are first-order costs.} Our full-state reconstruction needed about
$10^{5}$ shots for a 2\% relative error (\secref{sec:hhl_shots_results}),
and full tomography scales exponentially~\cite{quantum-tomography-complexity}.
On hardware every shot is a circuit execution, and noise multiplies the count.

\textit{Inexact solves are tolerated inside the nonlinear loop.} This is a positive finding of the Rolls-Royce work~\cite{lapworth2024qsvt} and our results are consistent with this. ~\heqref{eqn:linearsystem} is an inexact Newton step, so the outer loop can absorb an approximate update. With finite shots, the loop still reaches the classical solution to within tolerable $L_2$ errors after 15 iterations (\htablref{tab:shot-scaling-summary}). Matching the noise-free convergence rate, however, takes far more shots.

\textit{The software stack is part of the benchmark}. Between Qiskit 1.2.4 and 2.6.0 the default transpiler optimization level and the passes run at each level changed, altering both the circuit depth and the transpilation cost of the same \bff{HHL} circuit. Results such as those reported here are therefore only comparable when library versions, transpiler settings, and backend configuration are recorded with them. 

The present study is limited to a single, small benchmark ($N_{elem} \leq 5$, 14 qubits) whose iterative solves were executed on noise-free and finite-shot simulators. Running the full iterative loop on larger meshes, on noisy emulators and quantum hardware, and for multi-dimensional benchmarks remains future work.